\documentclass[aps,prd,twocolumn,10pt,nofootinbib,superscriptaddress]{revtex4-2}

\usepackage{amsmath,amssymb,amsfonts}
\usepackage{mathrsfs}
\usepackage{bm}
\usepackage{graphicx}
\usepackage{dcolumn}
\usepackage{booktabs}
\usepackage[hidelinks]{hyperref}

\begin{document}

\title{Conformal Optical Structure and Finite-Distance Lensing of Born--Infeld-$f(R)$ Black Holes}

\author{Salih Kibaro\u{g}lu}
\email{salihkibaroglu@maltepe.edu.tr}
\affiliation{Maltepe University, Faculty of Engineering and Natural Sciences, 34857 Istanbul, Turkey}

\date{\today}

\begin{abstract}
We investigate the optical properties of a static black hole in a quadratic Born--Infeld-$f(R)$ Palatini vacuum sector, establishing the supporting field equations and admissible parameter domain. The physical metric takes the Mannheim--Kazanas form and admits an exact conformal mapping to Schwarzschild--(A)dS, with isometric optical geometries. This correspondence explains the analytical photon-sphere structure, the absence of a linear correction to the critical impact parameter at fixed $\lambda$, and the universal strong-deflection coefficient $\bar a=1$. We derive finite-distance deflection and shadow observables, showing that they coincide with Kottler predictions at conformally mapped endpoints, while comparisons at fixed physical radii generally retain linear deformation sensitivity. The finite-distance strong-deflection regular coefficient is obtained in closed form, and a second-order weak-deflection expansion is verified numerically. On the admissible AdS branch, physical infinity maps to a finite Kottler radius, accounting for the nonzero limiting shadow angle. These results distinguish the optical consequences of conformal equivalence from the theory-dependent restrictions and endpoint prescriptions, demonstrating that the optical observables considered cannot independently identify the underlying gravitational action.
\end{abstract}

\maketitle
\raggedbottom

\section{Introduction}
\label{sec:introduction}

Black-hole optics provides a geometric probe of strong-field gravity and possible deviations from general relativity (GR). General treatments of gravitational lensing and its astrophysical and cosmological applications can be found in Refs.~\cite{Blandford:1991GravitationalLensing,Bartelmann:2010GravitationalLensing}. A complementary spacetime-based formulation, emphasizing the role of exact null geodesics, is reviewed in Ref.~\cite{Perlick:2004GravitationalLensing}. In static, spherically symmetric spacetimes, unstable circular null orbits govern the photon-sphere structure and, for the exterior configurations considered here, determine the critical impact parameter associated with photon capture. The photon-sphere radius, critical impact parameter, and observed shadow angle are nevertheless distinct quantities. In particular, identifying the critical impact parameter with a linear shadow radius requires suitable asymptotic and observational assumptions \cite{Perlick:2022Calculating}. For non-asymptotically flat geometries, the usual observer-at-infinity interpretation may fail: the measurable shadow is an angle in a local observer frame, and source and observer locations must be incorporated explicitly through finite-distance formulations \cite{Ishihara:2016Gravitational,Ono:2019TheEffects,Takizawa:2020Gravitational}.

Gravitational deflection probes the same null-geodesic structure in complementary regimes. Weak deflection describes trajectories sufficiently far from the compact object, whereas rays approaching a nondegenerate unstable photon orbit exhibit a logarithmic strong-deflection divergence. The associated expansion is characterized by coefficients determined by the local geometry near the photon sphere \cite{Bozza:2002Gravitational,Bozza:2007Strong}. The coefficient of the logarithmic divergence and the finite regular part encode different aspects of the optical geometry. At finite source and observer distances, additional endpoint contributions must be distinguished from the near-orbit divergence \cite{Ishihara:2017StrongFinite}.

Born--Infeld-inspired gravity has been developed in metric-affine and Palatini formulations \cite{vollick2004palatini,vollick2005born,Banados2010eddington}; general $f(R)$ theories have been extensively reviewed in Refs.~\cite{nojiri2011unified,Nojiri:2017Modified}, while their Palatini formulation is reviewed in Ref.~\cite{Olmo:2011uz}. Born--Infeld-$f(R)$ (BI-$f(R)$) models combine these ingredients \cite{makarenko2014born}, with applications to cosmology and de Sitter geometries \cite{Makarenko:2014nca,odintsov2014born,Elizalde:2016vsd,Kibaroglu:2023BIdS,Kibaroglu:2023CosmBI,Kibaroglu:2024UnimodularBI,Kibaroglu:2025AnisotropicBI}; broader developments are reviewed in Ref.~\cite{jimenez2018born}. Black holes in related Born--Infeld-inspired theories have been investigated in Refs.~\cite{Olmo:2014GeonicBH,Sotani:2014Properties,Bambi:2016BlackHole,Avelino:2016InnerStructure}. The static Born--Infeld-$f(R)$ black-hole metric studied here was obtained in our previous work \cite{Kibaroglu:2026BI_BH}, which examined its curvature, horizons, and thermodynamics. We retain that metric but revisit the supporting Palatini vacuum equations and reconstruct its curvature function, consistently accounting for the curvature dependence of the conformal factor. This distinction is necessary because the existence of a metric solution, the constraints imposed by its underlying action, and the physical admissibility of its exterior are separate questions.

The metric takes the Mannheim--Kazanas form \cite{Mannheim:1989MK}. Its relation to an Einstein geometry by a radial conformal transformation is established \cite{Schmidt:2000Duality}, and lensing in Mannheim--Kazanas and Schwarzschild--de Sitter spacetimes has previously been studied \cite{Lim:2017Exact}. Finite-distance strong-deflection lensing likewise has an established framework \cite{Bozza:2007Strong,Ishihara:2017StrongFinite}. Because null curves are preserved under suitable conformal rescalings, the geometric correspondence requires care when interpreting apparent parameter dependence. Consequently, the conformal map and its standard optical consequences are not claimed as new propagation effects.

The central question is instead how this optical structure is realized within a consistent BI-$f(R)$ Palatini vacuum branch. We identify the conformal freedom of the tuned field equations, explain the reciprocal-metric restriction selecting the static subclass, and determine its regular exterior domain. We then construct the exact conformal and endpoint maps and derive the photon-sphere, shadow, weak-deflection, and strong-deflection results in the physical areal coordinate. This distinguishes comparisons at fixed physical endpoint radii from those at corresponding conformal endpoints: apparent deformation effects in the former do not necessarily distinguish gravitational actions, since the latter give the same angular observables as the mapped Kottler configuration. Analytical finite-distance formulas, a weak-deflection expansion through total degree two in the adopted variables, and the strong-deflection regular term make this distinction explicit. We distinguish quantities fixed by the shared optical geometry from restrictions inherited from the Palatini field equations and from choices of physical observers. Schwarzschild--(A)dS metric limits serve as consistency checks, without presupposing an Einstein--Hilbert limit of the tuned action.

The paper is organized as follows. Section~\ref{sec:geometry} establishes the supporting action, admissible domain, and conformal optical map. Section~\ref{sec:null_geodesics} derives the null-geodesic equations and effective potential, while Sec.~\ref{sec:photon_sphere} analyzes circular photon orbits and their stability. Section~\ref{sec:shadow} considers the critical impact parameter and shadow. Weak- and strong-deflection analyses are presented in Secs.~\ref{sec:weak} and \ref{sec:strong}, respectively. Section~\ref{sec:optical_signatures} discusses the combined optical signatures, and Sec.~\ref{sec:conclusions} presents the conclusions.

\section{Born--Infeld-$f(R)$ Black-Hole Geometry}
\label{sec:geometry}

We retain the physical metric of Ref.~\cite{Kibaroglu:2026BI_BH}
and reconstruct its supporting curvature function, specify solution
constraints, and introduce the
optical parametrization.

\subsection{Conformal vacuum branch}
\label{subsec:fixed_action}

We use signature $(-+++)$, units $8\pi G=c=1$, and independently
vary the metric and a torsion-free connection with symmetric Ricci
tensor. The Palatini scalar $\mathcal R=g^{\mu\nu}R_{\mu\nu}(\Gamma)$
is distinguished from $R(g)$. The action is
\begin{equation}
\begin{split}
S={}&\frac1\epsilon\int d^4x
\left[\sqrt{-q}-\lambda_{\rm BI}\sqrt{-g}\right]\\
&+\frac\alpha2\int d^4x\sqrt{-g}\,\mathscr F(\mathcal R)+S_m,
\end{split}
\label{eq:fixed_action}
\end{equation}
where $q_{\mu\nu}=g_{\mu\nu}+\epsilon R_{\mu\nu}(\Gamma)$,
$q=\det q_{\mu\nu}$, and $q^{\mu\nu}$ is its matrix inverse.
Here $\epsilon\ne0$ has dimension $L^2$, $\alpha\ne0$ and
$\lambda_{\rm BI}$ are dimensionless, and
$[\mathscr F]=L^{-2}$. The curvature function $\mathscr F$ is
distinct from the metric function $F(x)$; likewise,
$\lambda_{\rm BI}$ is distinct from $\lambda=\Lambda M^2$. Matter is minimally coupled to $g_{\mu\nu}$ without
connection coupling. We use a vacuum background and test photons
following its physical-metric null geodesics.

The vacuum equations, obtained before imposing an ansatz, are
\begin{align}
0={}&\frac{\sqrt{-q}}{\sqrt{-g}}q^{\mu\nu}
-\left(\lambda_{\rm BI}-\frac{\alpha\epsilon}{2}\mathscr F\right)
g^{\mu\nu}
-\alpha\epsilon\mathscr F_{\mathcal R}\mathcal R^{\mu\nu},
\label{eq:fixed_metric_eom}\\
0={}&\nabla^\Gamma_\sigma\left[\sqrt{-q}q^{\mu\nu}
+\alpha\sqrt{-g}\mathscr F_{\mathcal R}g^{\mu\nu}\right],
\label{eq:fixed_connection_eom}
\end{align}
where $\mathscr F_{\mathcal R}=d\mathscr F/d\mathcal R$ and indices
of $R_{\mu\nu}(\Gamma)$ are raised using $g^{\mu\nu}$.
We select the conformal-Ricci branch
\begin{equation}
\begin{gathered}
R_{\mu\nu}(\Gamma)=\frac{\mathcal R}{4}g_{\mu\nu},\qquad
q_{\mu\nu}=p\,g_{\mu\nu},\\
p=1+\frac{\epsilon\mathcal R}{4}>0.
\end{gathered}
\label{eq:fixed_conformal_branch}
\end{equation}
For nonconstant $\mathcal R$, its metric equation determines a
quadratic curvature function on the sampled curvature interval.
Retaining the curvature dependence of $u$, we obtain the model
\begin{equation}
\alpha\mathscr F(\mathcal R)
=a\mathcal R^2-\mathcal R
+\frac{2(\lambda_{\rm BI}-1)}\epsilon,
\label{eq:fixed_quadratic}
\end{equation}
with $[a]=L^2$ (see Appendix~\ref{app:reconstruction}). The connection is then compatible with
\begin{equation}
\begin{gathered}
h_{\mu\nu}=u\,g_{\mu\nu},\qquad u=\xi\,\mathcal R>0,\\
\xi\equiv\epsilon/4+2a\ne0,\qquad [\xi]=L^2.
\end{gathered}
\label{eq:fixed_xi}
\end{equation}
Here $a$ and $\epsilon$, and hence $\xi$, are theory couplings
held constant when varying solutions; $u=\xi\mathcal R$ may vary
with curvature and position. 
Appendix~\ref{app:reconstruction} verifies both tensor equations
and derives the constant term. We retain the physical metric of
Ref.~\cite{Kibaroglu:2026BI_BH}, but consider its supporting curvature
reconstruction by including the dependence of $u$ on $\mathcal R$
during integration. The resulting curvature function supports the
restricted vacuum subclass specified here.

\subsection{Conformal freedom and selection of the static subclass}
\label{subsec:conformal_freedom}

Let $h_{\mu\nu}$ be an Einstein metric with
$R_{\mu\nu}(h)=h_{\mu\nu}/(4\xi)$. For any sufficiently smooth
positive function $u$ on the chosen patch, set
\begin{equation}
g_{\mu\nu}=u^{-1}h_{\mu\nu},\qquad \Gamma=\Gamma(h).
\label{eq:branch_general_family}
\end{equation}
Then $\mathcal R=u/\xi$ and
$R_{\mu\nu}(\Gamma)=(\mathcal R/4)g_{\mu\nu}$. For the reconstructed
quadratic action, the metric equation reduces to the identity
\begin{equation}
\begin{split}
0={}&p-\lambda_{\rm BI}+\frac{\alpha\epsilon}{2}\mathscr F
-\frac{\alpha\epsilon}{4}\mathcal R\mathscr F_{\mathcal R},\\
p+\alpha\mathscr F_{\mathcal R}={}&\xi\mathcal R=u.
\end{split}
\label{eq:branch_identities}
\end{equation}
The connection density is consequently
$\sqrt{-g}\,u g^{\mu\nu}=\sqrt{-h}\,h^{\mu\nu}$, verifying its
equation as well. The construction requires
$p=1+\epsilon u/(4\xi)>0$; for the selected $\epsilon<0$, $\xi<0$
theory this holds for every positive $u$.
Conversely, every nondegenerate solution in the specified
conformal-Ricci sector obeys $R_{\mu\nu}(h)=h_{\mu\nu}/(4\xi)$.
This statement concerns that sector, not all vacuum solutions of the action (see Appendix \ref{app:auxiliary_geometry}).

To identify the subclass used here, begin with
\begin{equation}
ds_g^2=-\mathcal A(r)dt^2+\mathcal B(r)dr^2+r^2d\Omega^2.
\end{equation}
Restrict to static spherical $u(r)$ and a patch where the auxiliary
areal radius $\varrho=r\sqrt u$ increases with $r$. In the static
region an auxiliary Einstein metric can be written locally as
\begin{equation}
\begin{gathered}
ds_h^2=-N^2\mathcal H(\varrho)dt^2
+\frac{d\varrho^2}{\mathcal H(\varrho)}+\varrho^2d\Omega^2,\\
\mathcal H(\varrho)=1-\frac{2\mu}{\varrho}
-\frac{\varrho^2}{12\xi},\qquad N>0.
\end{gathered}
\label{eq:branch_auxiliary_static}
\end{equation}
Here $N$ is constant and $\mu$ has dimension length. This local
form excludes constant-auxiliary-radius exceptional branches.
The physical product is
$\mathcal A\mathcal B=N^2u^{-2}(d\varrho/dr)^2$.
After fixing $r$ as physical areal radius, we impose the additional
restriction $\mathcal A\mathcal B=1$; it is not a remaining general
radial coordinate choice. With $y=u^{-1/2}$, it yields
\begin{equation}
\begin{gathered}
\frac{d\varrho}{dr}=\frac uN,\qquad y-r y'=\frac1N,\\
u(r)=\frac{N^2}{(1+\sigma r)^2},\qquad
\varrho=\frac{Nr}{1+\sigma r},
\end{gathered}
\label{eq:branch_reciprocal_selection}
\end{equation}
where $[\sigma]=L^{-1}$ and $1+\sigma r>0$ on this patch.
For the selected $M>0$, $\eta\leq0$ branch,
$\sigma=-\eta/(2M)\geq0$ and
$d\varrho/dr=N/(1+\sigma r)^2>0$ at every finite exterior
radius. Thus this radial patch covers the entire finite-radius
exterior considered here.
Writing $M=\mu/N$, the resulting physical metric function is
\begin{equation}
f(r)=(1+\sigma r)^2-\frac{2M}{r}(1+\sigma r)^3
-\frac{N^2r^2}{12\xi}.
\label{eq:branch_selected_metric}
\end{equation}
It is precisely the inherited metric below, with
\begin{equation}
\begin{gathered}
N^2=\frac4{C_2^2},\qquad \sigma=\frac{C_1}{C_2}
=-\frac{\eta}{2M},\\
\Lambda=\frac{N^2}{4\xi}
-\frac{3\eta^2(1+\eta)}{4M^2}.
\end{gathered}
\label{eq:branch_parameter_identification}
\end{equation}
Thus the reciprocal ansatz selects a consistent static subclass; the vacuum equations alone do not select its particular physical
conformal factor. The exterior restrictions derived below apply to
this subclass. The construction by itself establishes neither a
gauge symmetry of the full action nor a dynamical instability or
failure of an initial-value formulation. With physical matter
coupled to $g_{\mu\nu}$, identifying conformally related metrics as
the same physical state would require additional justification.
The optical predictions here are conditional on this specified
physical-metric subclass and its endpoint prescription.

\subsection{Metric function and parameter relations}
\label{subsec:metric}

The physical spacetime is described by the static and spherically symmetric line element
\begin{equation}
 ds^{2}=-f(r)dt^{2}+\frac{dr^{2}}{f(r)}+r^{2}\left(d\theta^{2}+\sin^{2}\theta\,d\phi^{2}\right),
 \label{eq:metric}
\end{equation}
where the exact metric function is
\begin{equation}
\begin{split}
 f(r)={}&-\frac{\Lambda}{3}r^{2}
 +\left(\frac{2C_{1}}{C_{2}}+3C_{1}^{2}C_{3}\right)r\\
 &-\frac{2M}{r}+1+3C_{1}C_{2}C_{3}.
\end{split}
\label{eq:f_original}
\end{equation}
Here, $\Lambda=-3C_{4}$ plays the role of an effective cosmological constant, whereas the mass parameter is related to the integration constants through
\begin{equation}
 M=-\frac{C_{2}^{2}C_{3}}{2}.
 \label{eq:Mrelation}
\end{equation}
Consequently, $M$ and $C_{3}$ cannot be varied independently. For $M>0$, Eq.~\eqref{eq:Mrelation} implies $C_{3}<0$.

The auxiliary metric compatible with the independent Palatini connection is conformally related to the physical metric,
\begin{equation}
 h_{\mu\nu}=u(r)g_{\mu\nu},
\end{equation}
with
\begin{equation}
 u(r)=\frac{4}{(C_{1}r+C_{2})^{2}}.
 \label{eq:u_function}
\end{equation}
Although the null trajectories considered below are defined with respect to the physical metric \eqref{eq:metric}, Eq.~\eqref{eq:u_function} is relevant when determining the admissible radial domain of the Palatini solution.

In geometrized units, the dimensions of the parameters appearing in the metric are
\begin{equation}
 \begin{gathered}
 [M]=[r]=L,\qquad [\Lambda]=L^{-2},\\
 [C_{1}]=L^{-1},\qquad [C_{2}]=1,\qquad [C_{3}]=L.
 \end{gathered}
 \label{eq:dimensions}
\end{equation}

\subsection{Reduced dimensionless parametrization}
\label{subsec:dimensionless}

A considerable simplification follows once the parameter relation \eqref{eq:Mrelation} is imposed from the outset. We introduce the dimensionless deformation parameter
\begin{equation}
 \eta\equiv C_{1}C_{2}C_{3},
 \label{eq:eta}
\end{equation}
together with
\begin{equation}
 x\equiv\frac{r}{M},\qquad \lambda\equiv\Lambda M^{2}.
 \label{eq:dimensionless_variables}
\end{equation}
Using Eq.~\eqref{eq:Mrelation}, one obtains
\begin{equation}
 \frac{C_{1}}{C_{2}}=-\frac{\eta}{2M},\qquad
 3C_{1}^{2}C_{3}=-\frac{3\eta^{2}}{2M}.
 \label{eq:parameter_reduction}
\end{equation}
Therefore,
\begin{equation}
 \frac{2C_{1}}{C_{2}}+3C_{1}^{2}C_{3}
 =-\frac{\eta}{M}\left(1+\frac{3}{2}\eta\right).
 \label{eq:linear_coefficient}
\end{equation}
The metric function then assumes the compact dimensionless form
\begin{equation}
 F(x)=1+3\eta-\frac{2}{x}
 -\left(\eta+\frac{3}{2}\eta^{2}\right)x
 -\frac{\lambda}{3}x^{2},
 \label{eq:Fdimensionless}
\end{equation}
where $F(x)\equiv f(Mx)$. After fixing the overall mass scale, the physical metric therefore depends only on the two dimensionless combinations
\begin{equation}
 \eta=C_{1}C_{2}C_{3},\qquad \lambda=\Lambda M^{2}.
 \label{eq:physical_parameters}
\end{equation}
In particular, the apparent dependence of
the metric on the three integration constants $C_{1}$, $C_{2}$,
and $C_{3}$ reduces to a single dimensionless deformation
parameter $\eta$ once the mass relation dictated by the exact
solution is imposed. This reduction is important for the
interpretation of parameter-dependent optical signatures, since
varying $C_{1}$, $C_{2}$, and $C_{3}$ independently would
overparametrize the physical metric.

The auxiliary conformal factor may likewise be expressed as
\begin{equation}
 u(x)
 =
 \frac{4}{C_{2}^{2}
 \left(1-\frac{\eta x}{2}\right)^{2}}.
 \label{eq:u_dimensionless}
\end{equation}
For $\eta>0$, the conformal factor diverges at
\begin{equation}
 x_{u}=\frac{2}{\eta}.
 \label{eq:xu}
\end{equation}
Since the independent Palatini connection is compatible with the
auxiliary metric, regularity of the complete solution requires more
than regularity of the physical metric alone. In particular, the pole
at $x_{u}$ must be tested directly in curvature quantities constructed
from the independent connection. This analysis is carried out in
Sec.~\ref{subsec:palatini_regularity}.

\subsection{Relations among the couplings and solution parameters}
\label{subsec:fixed_constraints}

For the metric--connection pair above, direct substitution gives
\begin{align}
\mathcal R(x)&=\frac{K}{M^2v(x)^2},\qquad v(x)=1-\frac{\eta x}{2},
\label{eq:fixed_Rprofile}\\
K&=3\eta^2(1+\eta)+4\lambda.
\label{eq:fixed_K}
\end{align}
Equation~\eqref{eq:fixed_xi} consequently requires
\begin{equation}
\xi\,C_2^2K=4M^2,
\label{eq:fixed_constraint}
\end{equation}
with the nondegeneracy conditions
\begin{equation}
\begin{gathered}
\xi\,K>0,\qquad K\ne0,\qquad v\ne0,\\
p(x)=1+\frac{\epsilon K}{4M^2v(x)^2}>0.
\end{gathered}
\label{eq:fixed_non_degeneracy}
\end{equation}
In particular, $K=0$ would give $u=\xi\,\mathcal R=0$ and is
excluded, including the exactly Ricci-flat point $\eta=\lambda=0$.
These conditions supplement exterior regularity and $F(x)>0$.

Holding the theory couplings and mass $M$ constant, the metric family is
realized by adjusting the solution constants according to
\begin{equation}
\begin{gathered}
C_2^2=\frac{4M^2}{\xi\,K},\qquad
C_3=-\frac{2M}{C_2^2},\\
C_1=-\frac{\eta C_2}{2M}.
\end{gathered}
\label{eq:fixed_scan}
\end{equation}
Holding $C_2$ fixed as well would instead hold $K$ fixed.
The numerical $K<0$ family below is supported by the same quadratic model
with $\xi<0$ and $\epsilon<0$, for which $p>1$. For example,
$\xi=\epsilon=-L_*^2$, $a=-3L_*^2/8$, and $M=L_*$ give
$C_2^2=-4/K$, with a fixed length $L_*$. Other choices must satisfy
Eq.~\eqref{eq:fixed_non_degeneracy}; for $\epsilon>0$, $K<0$,
and $\eta\leq0$, the strongest $p>0$ condition occurs at the horizon.

\subsection{Horizon structure and admissible exterior region}
\label{subsec:horizons}

The Killing horizons of the physical metric are determined by
\begin{equation}
 f(r_h)=0.
 \label{eq:horizon_condition}
\end{equation}
In terms of $x_h=r_h/M$, this condition becomes
\begin{equation}
 -\frac{\lambda}{3}x_h^{3}
 -\left(\eta+\frac{3}{2}\eta^{2}\right)x_h^{2}
 +(1+3\eta)x_h-2=0.
 \label{eq:horizon_cubic}
\end{equation}
Thus, the horizon structure is governed entirely by $(\eta,\lambda)$.

Rather than using the explicit Cardano representation of the roots, it is more informative to characterize their number and nature through the discriminant of the cubic \eqref{eq:horizon_cubic}. A direct calculation gives
\begin{equation}
 \Delta_h=-\frac{1}{12}
 \left(3\eta^{3}+3\eta^{2}+4\lambda\right)
 \left(27\eta^{3}+27\eta^{2}+36\lambda-4\right).
 \label{eq:horizon_discriminant}
\end{equation}
For $\lambda\neq0$, the horizon equation is a cubic
polynomial. Its discriminant determines the number
of distinct real roots: $\Delta_h>0$ corresponds
to three distinct real roots, whereas $\Delta_h<0$
corresponds to one real root and a complex-conjugate
pair. The condition $\Delta_h=0$ identifies degenerate
roots. When $\lambda=0$, the equation has lower degree
and its roots must be analyzed separately. In all
cases, only positive roots bounding an appropriate
static region can represent physical horizons.

This distinction is important for the optical problem. A statement that the horizon equation possesses a single real root is valid only for the corresponding parameter sector and should not be imposed globally on the full $(\eta,\lambda)$ parameter space. In particular, the de Sitter sector may contain both black-hole and cosmological horizons, whereas the anti--de Sitter sector has a different large-radius structure.

For $\lambda<0$, the metric behaves as
\begin{equation}
 F(x)\sim-\frac{2}{x},\qquad x\rightarrow0^{+},
 \label{eq:F_origin}
\end{equation}
and
\begin{equation}
 F(x)\sim\frac{|\lambda|}{3}x^{2},\qquad x\rightarrow\infty,
 \label{eq:F_infinity_AdS}
\end{equation}
respectively. Hence $F(x)$ changes sign at least once on the positive radial axis. The physically relevant black-hole event horizon will be denoted
by $x_{+}$. The exterior region relevant to the optical analysis
must belong to a connected static domain satisfying
\begin{equation}
 F(x)>0.
 \label{eq:static_region}
\end{equation}
For asymptotically AdS configurations with a single black-hole
horizon, the relevant static region is typically $x>x_{+}$.
For de Sitter configurations possessing a cosmological horizon
$x_{c}$, the static region instead lies between the black-hole
and cosmological horizons,
\begin{equation}
 x_{+}<x<x_{c}.
 \label{eq:dS_static_region}
\end{equation}

Consequently, the existence of a positive solution of
Eq.~(\ref{eq:horizon_cubic}) is not by itself sufficient to
establish the physical admissibility of a circular photon orbit.
A candidate photon-sphere radius $x_{\rm ph}$ must lie within the
appropriate connected static region and satisfy
\begin{equation}
 F(x_{\rm ph})>0.
 \label{eq:photon_admissibility_preliminary}
\end{equation}
In the AdS sector with a single event horizon this additionally
requires
\begin{equation}
 x_{\rm ph}>x_{+},
\end{equation}
whereas in a de Sitter static patch one requires
\begin{equation}
 x_{+}<x_{\rm ph}<x_{c}.
\end{equation}
These conditions will be examined explicitly after deriving the
circular-null-orbit equation.

\subsection{Palatini regularity and the AdS parameter domain}
\label{subsec:palatini_regularity}

The optical trajectories are governed by the physical metric
$g_{\mu\nu}$, whereas the underlying Palatini theory also
contains the independent connection $\Gamma^\alpha_{\mu\nu}$
as a fundamental geometrical variable \cite{Olmo:2011uz}.
This connection is compatible with the auxiliary metric
$h_{\mu\nu}=u(r)g_{\mu\nu}$. When assessing exterior
regularity, it is important to distinguish curvature
invariants constructed entirely from $h_{\mu\nu}$ from
the Palatini scalar obtained by contracting the
independent Ricci tensor with the physical metric.
In the present analysis, we require the latter scalar
to remain finite throughout the physical exterior.

We define the Palatini Ricci scalar by
\begin{equation}
 \mathcal{R}_{\Gamma}
 \equiv
 g^{\mu\nu}R_{\mu\nu}(\Gamma)=\mathcal R.
 \label{eq:RGamma_def}
\end{equation}
For the conformal relation $h_{\mu\nu}=u g_{\mu\nu}$ in four
spacetime dimensions, one finds
\begin{equation}
 \mathcal{R}_{\Gamma}
 =
 R(g)
 -3\Box\ln u
 -\frac{3}{2}(\nabla\ln u)^{2},
 \label{eq:RGamma_conformal}
\end{equation}
where all derivatives on the right-hand side are constructed from
the physical metric. Using Eq.~\eqref{eq:u_function}, this becomes
\begin{equation}
\begin{aligned}
\mathcal R_\Gamma={}&R(g)-\frac{12C_1^2 f(r)}{(C_1r+C_2)^2}\\
&+\frac{6C_1}{C_1r+C_2}\left[f'(r)+\frac{2f(r)}r\right].
\end{aligned}
\label{eq:RGamma_explicit}
\end{equation}
This expression has been independently verified by constructing the
Ricci tensor directly from the Levi--Civita connection of
$h_{\mu\nu}$.

For $\eta\neq0$, the conformal factor has a pole at
$r_u=-C_2/C_1$. Using the exact curvature profile
\eqref{eq:fixed_Rprofile}, the Palatini scalar becomes
\begin{equation}
\mathcal R_\Gamma
=
\frac{K}{M^2v(x)^2}
=
\frac{4K}{\eta^2(r-r_u)^2}.
\label{eq:RGamma_pole}
\end{equation}
Thus, for $K\neq0$, the Palatini scalar has an
exact double pole at $r=r_u$. The physical Ricci
scalar $R(g)$, by contrast, remains finite at
this surface. In dimensionless variables,
\begin{equation}
 \left.R(g)\right|_{x=x_{u}}
 =
 \frac{3\eta^{2}(1+\eta)+4\lambda}{M^{2}}.
 \label{eq:Rg_xu}
\end{equation}
Therefore, whenever $f(r_{u})\neq0$, the surface $x=x_{u}$ is an
independent-connection curvature singularity even though the physical
metric curvature remains finite there.

The consequences are particularly transparent in the AdS sector. We
write
\begin{equation}
 \lambda=-\lambda_{\rm A},
 \qquad
 \lambda_{\rm A}>0,
\end{equation}
and introduce
\begin{equation}
 K(\eta,\lambda_{\rm A})
 \equiv
 3\eta^{2}(1+\eta)-4\lambda_{\rm A}.
 \label{eq:K_def}
\end{equation}
The horizon discriminant \eqref{eq:horizon_discriminant} then reduces
to
\begin{equation}
 \Delta_{h}
 =
 \frac{K(4-9K)}{12}.
 \label{eq:Delta_K}
\end{equation}
Moreover, the metric evaluated at the physical photon sphere and at
the auxiliary pole satisfies
\begin{equation}
 F(x_{\rm ph})
 =
 \frac{4-9K}{3(2+3\eta)^{2}},
 \label{eq:Fph_K}
\end{equation}
and
\begin{equation}
 F(x_{u})
 =
 -\frac{K}{3\eta^{2}}.
 \label{eq:Fu_K}
\end{equation}
The two discriminant boundaries admit simple algebraic
factorizations, although their repeated roots do not
necessarily represent physical degenerate horizons.
Defining $P_h(x)\equiv xF(x)$, at $K=0$ one obtains
\begin{equation}
 P_{h}(x)
 =
 \frac{1}{4}(\eta x-2)^{2}
 \left[(1+\eta)x-2\right],
 \label{eq:Ph_K0}
\end{equation}
For $\eta\neq0$, the repeated algebraic root is
$x_u=2/\eta$, which corresponds to a positive-radius
degenerate horizon only when $\eta>0$. Moreover, the
$K=0$ locus is excluded from the selected nondegenerate
vacuum branch. At $K=4/9$,
\begin{equation}
 P_{h}(x)
 =
 \frac{1}{108}
 \left[(3\eta-1)x-6\right]
 \left[(2+3\eta)x-6\right]^{2},
 \label{eq:Ph_K49}
\end{equation}
The repeated root is $x=6/(2+3\eta)$, provided
$2+3\eta\neq0$, and coincides with the formal
photon-sphere radius. Its interpretation as a
physical degenerate horizon additionally requires
a positive radius and an admissible static region.

For
\begin{equation}
 -\frac{2}{3}<\eta<0,
\end{equation}
the auxiliary pole lies at negative radius and therefore does not
intersect the physical exterior. The sign structure of the horizon
polynomial implies exactly one positive horizon, while
$F(x_{\rm ph})>0$ throughout this interval. Hence
\begin{equation}
 x_{+}<x_{\rm ph}.
\end{equation}
For $\eta>0$, the conformal pole lies at a finite
positive physical radius outside the event horizon.
Although the auxiliary Einstein-space curvature
invariants remain finite toward the corresponding
Kottler conformal boundary, the Palatini scalar
$\mathcal R_\Gamma$, contracted with the physical
metric, diverges at $r=r_u$. We therefore exclude
this branch by requiring the Palatini scalar to
remain finite throughout the physical exterior.

With this regularity criterion, but before imposing
the fixed-theory coupling constraints
\eqref{eq:fixed_constraint}--
\eqref{eq:fixed_non_degeneracy}, the retained AdS
parameter range is
\begin{equation}
-\frac{2}{3}<\eta\leq0.
\label{eq:eta_AdS_regular}
\end{equation}
\subsection{Admissible branch and horizon ordering}
\label{subsec:stage2_domain}

We now intersect the geometric domain with the vacuum-branch
conditions. In the numerical theory chosen in
Sec.~\ref{subsec:fixed_constraints}, $\xi<0$ and $\epsilon<0$.
The normalization constraint requires $K<0$, while
$\mathcal R<0$ makes $p>1$ at every finite exterior radius.
Thus the necessary and sufficient background conditions for a
regular AdS exterior containing the physical photon sphere on
this branch are
\begin{equation}
\begin{gathered}
-\frac23<\eta\leq0,\\
\lambda< -\frac34\eta^2(1+\eta).
\end{gathered}
\label{eq:stage2_domain}
\end{equation}
The strict $K<0$ condition also ensures $\lambda<0$ and excludes
the degenerate $K=0$ locus. Each point is realized within the same
quadratic model by Eq.~\eqref{eq:fixed_scan}.

To prove horizon existence and ordering, write $P_h=xF(x)$.
For $-2/3<\eta\leq0$ and $\lambda<0$, its descending
coefficients have signs
$[+,+,\operatorname{sgn}(1+3\eta),-]$, with any zero
coefficient omitted. Descartes' rule gives exactly one positive
root $x_+$; existence also follows from $P_h(0)=-2$ and
$P_h(\infty)>0$. Hence $F>0$ for all $x>x_+$.
In the selected $K<0$ sector,
\begin{equation}
\Delta_h=\frac{K(4-9K)}{12}<0,\qquad
F(x_{\rm ph})=\frac{4-9K}{3(2+3\eta)^2}>0,
\label{eq:domain_K_summary}
\end{equation}
so the positive horizon is simple and
\begin{equation}
0<x_+<x_{\rm ph}=\frac6{2+3\eta}.
\label{eq:stage2_ordering}
\end{equation}
For $\eta\leq0$, $v=1-\eta x/2\geq1$ on the positive axis.
The auxiliary metric is therefore nondegenerate at every finite
exterior radius, and its connection curvature has no exterior pole.
This is a background admissibility result, not a stability statement.

For completeness, other signs of the theory couplings are tested by
$\xi K>0$ and $p>0$ within the same geometric photon-sphere
domain. If $\epsilon K\geq0$, $p\geq1$ automatically; if
$\epsilon K<0$, the necessary and sufficient exterior condition is
\begin{equation}
1+\frac{\epsilon K}{4M^2v(x_+)^2}>0,
\label{eq:stage2_p_horizon}
\end{equation}
because $v$ is nondecreasing for $\eta\leq0$.
Those other theories are not mixed into the numerical scan below.

\subsection{Schwarzschild--(A)dS and Schwarzschild metric limits}
\label{subsec:limits}

The Schwarzschild--(A)dS limit of the black-hole geometry is
obtained by setting
\begin{equation}
 C_{1}=0,
\end{equation}
which corresponds to
\begin{equation}
 \eta=0.
\end{equation}
The dimensionless metric function
(\ref{eq:Fdimensionless}) then reduces to
\begin{equation}
 F(x)
 =
 1-\frac{2}{x}-\frac{\lambda}{3}x^{2},
 \label{eq:SdS_dimensionless}
\end{equation}
or, equivalently,
\begin{equation}
 f(r)
 =
 1-\frac{2M}{r}-\frac{\Lambda r^{2}}{3},
 \label{eq:SdS_metric}
\end{equation}
which is the Schwarzschild--(A)dS geometry. On the selected vacuum
branch its constants must obey $\xi\,C_2^2\Lambda=1$, and
$p=1+\epsilon\Lambda>0$. The $\xi<0$ choice realizes its AdS
member. These are metric limits, rather than an Einstein--Hilbert
action limit: the linear-curvature terms of the action cancel
(Appendix~\ref{app:field_verification}).

At the level of the physical metric and optical expressions, the
Schwarzschild benchmark follows upon additionally taking
\begin{equation}
 \lambda\rightarrow0,
\end{equation}
so that
\begin{equation}
 F(x)=1-\frac{2}{x}.
 \label{eq:Sch_dimensionless}
\end{equation}
Accordingly, the Schwarzschild horizon is located at
\begin{equation}
 x_{+}=2.
\end{equation}

The exactly Ricci-flat point $\eta=\lambda=0$ has $u=0$ for finite
fixed $\xi$ and is excluded from this branch. Schwarzschild formulas
below are therefore metric-level optical benchmarks; approaching
them need not give a nondegenerate limit of all fundamental fields.

\subsection{Exact conformal optical structure}
\label{subsec:conformal_optics}

The metric belongs exactly to the Mannheim--Kazanas family
\cite{Mannheim:1989MK}, not only to its weak-deformation expansion.
Writing its lapse as
\begin{equation}
f_{\rm MK}=1-3B\gamma-\frac{B(2-3B\gamma)}r+\gamma r-kr^2,
\label{eq:stage3_MK}
\end{equation}
the identification is
\begin{equation}
\begin{gathered}
B=\frac{2M}{2+3\eta},\qquad
\gamma=-\frac{\eta(2+3\eta)}{2M},\qquad k=\frac\Lambda3.
\end{gathered}
\label{eq:stage3_MK_parameters}
\end{equation}
Here $B$ is an integration constant of that metric and is not the
impact parameter $b$. Equality of metrics does not identify the
Palatini action with the Weyl-squared action.
Mass parameterizations using $\sqrt{1-6M\gamma}$ must retain the
sign of $1+3\eta$; the algebraic form above applies also when
$-2/3<\eta<-1/3$.

The associated conformal relation to an Einstein metric is known
\cite{Schmidt:2000Duality}. For the present parameters, set
\begin{equation}
v=1-\frac{\eta r}{2M},\qquad \rho=\frac r v,\qquad
d\widetilde s^2=v^{-2}ds^2.
\label{eq:stage3_map}
\end{equation}
Since $d\rho/dr=v^{-2}$, substitution gives
\begin{equation}
d\widetilde s^2=-H(\rho)dt^2+\frac{d\rho^2}{H(\rho)}
+\rho^2d\Omega^2,
\label{eq:stage3_Kottler}
\end{equation}
where
\begin{equation}
\begin{gathered}
H(\rho)=\frac{f(r)}{v^2}
=1-\frac{2M}{\rho}-\frac{\Lambda_{\rm eff}}3\rho^2,\\
\lambda_{\rm eff}\equiv\Lambda_{\rm eff}M^2
=\lambda+\frac34\eta^2(1+\eta)=\frac K4.
\end{gathered}
\label{eq:stage3_effective_lambda}
\end{equation}
The auxiliary metric is $h_{\mu\nu}=(4/C_2^2)\widetilde g_{\mu\nu}$,
consistent with $C_2^2\Lambda_{\rm eff}=1/\xi$ from the action
constraint. No transformation of the physical matter coupling is
assumed.

The optical metrics are isometric under Eq.~\eqref{eq:stage3_map}:
\begin{equation}
\frac{dr^2}{f^2}+\frac{r^2}{f}d\Omega^2
=\frac{d\rho^2}{H^2}+\frac{\rho^2}{H}d\Omega^2.
\label{eq:stage3_optical_isometry}
\end{equation}
Consequently the azimuthal trajectories and local angles of
corresponding static observers agree. With the same time coordinate,
$b=L/E$ is unchanged when the null affine parameter is transformed.
For each endpoint, $\rho_i=r_i/v_i$ and
\begin{equation}
\frac{b\sqrt{f(r_i)}}{r_i}
=\frac{b\sqrt{H(\rho_i)}}{\rho_i}.
\label{eq:stage3_angle_identity}
\end{equation}
Thus both the finite-distance deflection defined below and the
angular capture boundary are Kottler quantities evaluated at the
mapped endpoints. Exact Mannheim--Kazanas lensing has already been
studied in Ref.~\cite{Lim:2017Exact}; the map expresses this known
optical structure in the present parameters and endpoint domain.

The map also specifies a global restriction. For $-2/3<\eta<0$,
\begin{equation}
\begin{gathered}
r\in(r_+,\infty)\quad\longleftrightarrow\quad
\rho\in(\rho_+,\rho_B),\\
\rho_B=\frac{2M}{|\eta|}>3M.
\end{gathered}
\label{eq:stage3_global_domain}
\end{equation}
The physical AdS boundary maps to a finite-radius surface of the
Kottler metric, not to its conformal infinity. Also $K<0$ implies
$\Lambda_{\rm eff}<0$. The limit $\eta=0$ gives $v=1$ and
$\rho_B=\infty$. Optical comparisons must preserve this endpoint
mapping and domain; for $\eta\ne0$, the two physical spacetimes are not isometric.

\section{Null geodesics and effective potential}
\label{sec:null_geodesics}

By spherical symmetry, null geodesics may be restricted to the equatorial plane,
\begin{equation}
 \theta=\frac{\pi}{2},
 \qquad
 \dot{\theta}=0,
\end{equation}
where an overdot denotes differentiation with respect to an affine parameter $\tau$.

\subsection{Null geodesic equations}
\label{subsec:null_equations}

For the metric (\ref{eq:metric}), the geodesic Lagrangian in the equatorial plane can be written as
\begin{equation}
 2\mathcal{L}
 =
 -f(r)\dot{t}^{\,2}
 +\frac{\dot{r}^{\,2}}{f(r)}
 +r^{2}\dot{\phi}^{\,2}.
 \label{eq:geodesic_lagrangian}
\end{equation}
The cyclic coordinates $t$ and $\phi$ give rise to two conserved quantities,
\begin{equation}
 E=f(r)\dot{t},
 \label{eq:energy}
\end{equation}
and
\begin{equation}
 L=r^{2}\dot{\phi},
 \label{eq:angular_momentum}
\end{equation}
which are identified, respectively, with the conserved energy and angular momentum of the photon.

For null geodesics,
\begin{equation}
 g_{\mu\nu}\dot{x}^{\mu}\dot{x}^{\nu}=0.
 \label{eq:null_condition}
\end{equation}
Substituting Eqs.~(\ref{eq:energy}) and
(\ref{eq:angular_momentum}) into Eq.~(\ref{eq:null_condition})
gives
\begin{equation}
 \dot{r}^{\,2}
 =
 E^{2}
 -
 \frac{L^{2}}{r^{2}}f(r).
 \label{eq:radial_equation}
\end{equation}
It is therefore convenient to introduce the effective potential
\begin{equation}
 V_{\rm eff}(r)
 =
 \frac{L^{2}}{r^{2}}f(r),
 \label{eq:effective_potential}
\end{equation}
so that the radial equation takes the standard form
\begin{equation}
 \dot{r}^{\,2}+V_{\rm eff}(r)=E^{2}.
 \label{eq:radial_effective}
\end{equation}

For the BI-$f(R)$ geometry, the effective potential is explicitly
\begin{equation}
\begin{split}
\frac{V_{\rm eff}(r)}{L^{2}}={}&-\frac\Lambda3+\frac{1+3C_1C_2C_3}{r^2}\\
&+\frac1r\left(\frac{2C_1}{C_2}+3C_1^2C_3\right)-\frac{2M}{r^3}.
\end{split}
\label{eq:Veff_original}
\end{equation}
In terms of the dimensionless variables introduced in
Sec.~\ref{subsec:dimensionless}, this becomes
\begin{equation}
 \frac{M^{2}V_{\rm eff}}{L^{2}}
 =
 \frac{F(x)}{x^{2}},
 \label{eq:Veff_dimensionless_def}
\end{equation}
with
\begin{equation}
  \frac{F(x)}{x^{2}}
 =
 -\frac{\lambda}{3}
 -\frac{\eta+\frac{3}{2}\eta^{2}}{x}
 +\frac{1+3\eta}{x^{2}}
 -\frac{2}{x^{3}}.
 \label{eq:Veff_dimensionless}
\end{equation}
Equation~(\ref{eq:Veff_dimensionless}) makes explicit how the
BI-$f(R)$ deformation modifies the radial potential
experienced by null particles.

\subsection{Impact parameter and turning points}
\label{subsec:impact_turning}

Introducing the impact parameter
\begin{equation}
 b\equiv\frac{L}{E},
 \label{eq:impact_parameter}
\end{equation}
the radial equation may equivalently be expressed as
\begin{equation}
 \dot{r}^{\,2}
 =
 E^{2}
 \left[
 1-\frac{b^{2}f(r)}{r^{2}}
 \right].
 \label{eq:radial_b}
\end{equation}
A radial turning point $r_{0}$ therefore satisfies
\begin{equation}
 b^{2}
 =
 \frac{r_{0}^{2}}{f(r_{0})},
 \label{eq:b_turning}
\end{equation}
provided that $r_{0}$ belongs to the relevant static region,
$f(r_{0})>0$.

It is also useful to eliminate the affine parameter in favor of
the azimuthal coordinate. Using Eq.~(\ref{eq:angular_momentum}),
one obtains
\begin{equation}
 \left(\frac{dr}{d\phi}\right)^{2}
 =
 \frac{r^{4}}{b^{2}}
 -
 r^{2}f(r).
 \label{eq:orbit_r}
\end{equation}
Defining the dimensionless impact parameter
\begin{equation}
 \beta\equiv\frac{b}{M},
 \label{eq:dimensionless_impact}
\end{equation}
Eq.~(\ref{eq:orbit_r}) becomes
\begin{equation}
 \left(\frac{dx}{d\phi}\right)^{2}
 =
 \frac{x^{4}}{\beta^{2}}
 -
 x^{2}F(x).
 \label{eq:orbit_x}
\end{equation}
Using Eq.~(\ref{eq:Fdimensionless}), this may be written explicitly as
\begin{equation}
 \left(\frac{dx}{d\phi}\right)^{2}
 =
 \left(
 \frac{1}{\beta^{2}}+\frac{\lambda}{3}
 \right)x^{4}
 +
 \left(\eta+\frac{3}{2}\eta^{2}\right)x^{3}
 -(1+3\eta)x^{2}
 +2x.
 \label{eq:orbit_x_explicit}
\end{equation}
This equation will provide the starting point for the weak-deflection
analysis developed below.

\subsection{Circular null orbits}
\label{subsec:circular_null}

In a static, spherically symmetric spacetime, a photon
sphere is a symmetry-invariant photon surface
\cite{Claudel:2001TheGeometry}. A circular photon orbit at $r=r_{\rm ph}$ requires both vanishing
radial velocity and vanishing radial acceleration. In terms of the
effective potential, these conditions are
\begin{equation}
 V_{\rm eff}(r_{\rm ph})=E^{2},
 \label{eq:circular_condition_1}
\end{equation}
and
\begin{equation}
 \left.
 \frac{dV_{\rm eff}}{dr}
 \right|_{r=r_{\rm ph}}
 =0.
 \label{eq:circular_condition_2}
\end{equation}
Using Eq.~(\ref{eq:effective_potential}), the second condition reduces
to
\begin{equation}
  r_{\rm ph}f'(r_{\rm ph})
 -
 2f(r_{\rm ph})
 =0.
 \label{eq:photon_general}
\end{equation}
Equivalently, in dimensionless variables,
\begin{equation}
  x_{\rm ph}F'(x_{\rm ph})
 -
 2F(x_{\rm ph})
 =0.
 \label{eq:photon_general_dimensionless}
\end{equation}

The stability of a circular null orbit is determined by the second
derivative of the effective potential. Using
Eq.~(\ref{eq:photon_general}), one finds
\begin{equation}
 \left.
 \frac{d^{2}V_{\rm eff}}{dr^{2}}
 \right|_{r_{\rm ph}}
 =
 \frac{L^{2}}{r_{\rm ph}^{4}}
 \left[
 r_{\rm ph}^{2}f''(r_{\rm ph})
 -
 2f(r_{\rm ph})
 \right].
 \label{eq:Veff_second}
\end{equation}
Hence an unstable circular photon orbit satisfies
\begin{equation}
 r_{\rm ph}^{2}f''(r_{\rm ph})
 -
 2f(r_{\rm ph})
 <0,
 \label{eq:unstable_condition}
\end{equation}
or, equivalently,
\begin{equation}
 2f(r_{\rm ph})
 -
 r_{\rm ph}^{2}f''(r_{\rm ph})
 >0.
 \label{eq:unstable_condition_alt}
\end{equation}

Equations~\eqref{eq:photon_general_dimensionless} and
\eqref{eq:unstable_condition} determine unstable circular null orbits.

\section{Photon sphere and critical null orbits}
\label{sec:photon_sphere}

Applying the circular-null-orbit condition of Sec.~\ref{sec:null_geodesics}
to the exact metric yields a factorized photon-sphere equation.

\subsection{Exact photon-sphere equation}
\label{subsec:exact_photon_equation}

For the metric function (\ref{eq:f_original}), the condition
\begin{equation}
 r f'(r)-2f(r)=0
 \label{eq:photon_condition_repeat}
\end{equation}
gives
\begin{equation}
 \left(
 \frac{2C_{1}}{C_{2}}+3C_{1}^{2}C_{3}
 \right)r^{2}
 +
 2\left(1+3C_{1}C_{2}C_{3}\right)r
 -6M
 =0.
 \label{eq:photon_equation_original}
\end{equation}
An immediate consequence of Eq.~(\ref{eq:photon_equation_original})
is that the cosmological constant does not appear explicitly in the
circular-null-orbit equation. This cancellation is analogous to that
occurring in the Schwarzschild--(A)dS geometry and follows from the
fact that the $\Lambda$ contribution to $f(r)/r^{2}$ is independent
of $r$.

Using the exact mass relation
\begin{equation}
 M=-\frac{C_{2}^{2}C_{3}}{2},
\end{equation}
Eq.~(\ref{eq:photon_equation_original}) can be factorized as
\begin{equation}
  \frac{
 (C_{1}r+C_{2})
 \left[
 (2+3C_{1}C_{2}C_{3})r
 +3C_{2}^{2}C_{3}
 \right]
 }{C_{2}}
 =0.
 \label{eq:photon_factor_original}
\end{equation}
Therefore, two formal circular-null-orbit branches arise,
\begin{equation}
 r_{u}=-\frac{C_{2}}{C_{1}},
 \label{eq:ru_original}
\end{equation}
and
\begin{equation}
 r_{\rm ph}
 =
 -\frac{3C_{2}^{2}C_{3}}
 {2+3C_{1}C_{2}C_{3}}
 =
 \frac{6M}{2+3C_{1}C_{2}C_{3}}.
 \label{eq:rph_original}
\end{equation}

The same structure becomes particularly transparent in terms of the
dimensionless variables introduced in Sec.~\ref{subsec:dimensionless}.
Equation~(\ref{eq:photon_general_dimensionless}) reduces to
\begin{equation}
 \left(\eta+\frac{3}{2}\eta^{2}\right)x^{2}
 -2(1+3\eta)x
 +6
 =0,
 \label{eq:photon_quadratic}
\end{equation}
which factorizes exactly as
\begin{equation}
  \frac{1}{2}
 (\eta x-2)
 \left[(2+3\eta)x-6\right]
 =0.
 \label{eq:photon_factor_dimensionless}
\end{equation}
The corresponding roots are
\begin{equation}
 x_{u}=\frac{2}{\eta},
 \label{eq:xu_photon}
\end{equation}
and
\begin{equation}
  x_{\rm ph}
 =
 \frac{6}{2+3\eta}
 =
 \frac{3}{1+\frac{3}{2}\eta}.
 \label{eq:xph_exact}
\end{equation}

Equation~(\ref{eq:xph_exact}) is an exact result and is the
inverse image of $\rho_{\rm ph}=3M$ under Eq.~\eqref{eq:stage3_map}. In particular,
the location of the physically relevant photon-sphere branch is
independent of $\lambda=\Lambda M^{2}$, while depending only on the
BI-$f(R)$ deformation parameter $\eta$.

\subsection{Physical and auxiliary branches}
\label{subsec:photon_branches}

The first root in Eq.~(\ref{eq:xu_photon}) coincides exactly with the
surface at which the auxiliary conformal factor
(\ref{eq:u_dimensionless}) diverges,
\begin{equation}
 1-\frac{\eta x_{u}}{2}=0.
\end{equation}
Thus,
\begin{equation}
 x_{u}=\frac{2}{\eta}
\end{equation}
is simultaneously a formal circular-null-orbit solution of the
physical metric and the pole of the auxiliary metric associated
with the independent Palatini connection.

For $\eta<0$, this root lies at negative $x$ and is therefore
irrelevant to the positive radial domain. For $\eta>0$, however,
$x_{u}$ is positive. Moreover, comparison with
Eq.~(\ref{eq:xph_exact}) gives
\begin{equation}
 \frac{x_{u}}{x_{\rm ph}}
 =
 \frac{2+3\eta}{3\eta}
 =
 1+\frac{2}{3\eta}>1,
 \qquad
 \eta>0.
 \label{eq:branch_ratio}
\end{equation}
Hence, whenever $\eta>0$, the auxiliary pole lies at a larger radius
than the candidate physical photon sphere.

As established in Sec.~\ref{subsec:palatini_regularity},
the Palatini scalar
$\mathcal R_\Gamma=g^{\mu\nu}R_{\mu\nu}(\Gamma)$
diverges at $x=x_u$ for $K\neq0$. This divergence
should not be confused with an intrinsic curvature
singularity of the auxiliary Einstein geometry,
whose Ricci invariants remain finite toward the
corresponding conformal boundary.

For $\eta>0$, the metric-level configurations
with an exterior photon sphere satisfying
$x_+<x_{\rm ph}<x_u$ and $F(x_u)>0$ therefore
contain a divergence of the Palatini scalar
at a finite physical radius. We exclude these
configurations by imposing the regularity
criterion specified in
Sec.~\ref{subsec:palatini_regularity}.
The root $x_u$ will henceforth be referred to
as the formal auxiliary branch, although it
is not a second finite-radius photon orbit
of the mapped Kottler geometry.

The second solution, Eq.~(\ref{eq:xph_exact}), is continuously
connected to the Schwarzschild photon sphere. Indeed,
\begin{equation}
 \lim_{\eta\rightarrow0}x_{\rm ph}=3.
 \label{eq:xph_sch_limit}
\end{equation}
We therefore identify this branch as the candidate physical photon
sphere.

For positive mass, positivity of its radius requires
\begin{equation}
 2+3\eta>0,
\end{equation}
or equivalently
\begin{equation}
 \eta>-\frac{2}{3}.
 \label{eq:eta_photon_positive}
\end{equation}
For weak deviations from the Schwarzschild geometry,
Eq.~(\ref{eq:xph_exact}) admits the expansion
\begin{equation}
 x_{\rm ph}
 =
 3
 \left(
 1-\frac{3}{2}\eta
 +\frac{9}{4}\eta^{2}
 -\frac{27}{8}\eta^{3}
 +\mathcal{O}(\eta^{4})
 \right).
 \label{eq:xph_expansion}
\end{equation}
Formally, positive values of $\eta$ shift the photon sphere inward,
whereas negative values shift it outward. However, on the globally
regular AdS branch \eqref{eq:eta_AdS_regular}, only $\eta\leq0$ is
admissible, so the BI-$f(R)$ deformation shifts the physical
photon sphere outward relative to the Schwarzschild--AdS value. In fact,
\begin{equation}
 \frac{d x_{\rm ph}}{d\eta}
 =
 -\frac{18}{(2+3\eta)^{2}}<0
 \label{eq:xph_monotonic}
\end{equation}
throughout the domain (\ref{eq:eta_photon_positive}).

\subsection{Stability of the circular null orbits}
\label{subsec:photon_stability}

To determine the stability of the two branches, it is convenient to
introduce the dimensionless effective-potential function
\begin{equation}
 \mathcal{U}(x)\equiv\frac{F(x)}{x^{2}}.
 \label{eq:U_dimensionless}
\end{equation}
At a circular null orbit, where
$xF'-2F=0$, its second derivative takes the form
\begin{equation}
 \mathcal{U}''(x)
 =
 \frac{x^{2}F''(x)-2F(x)}{x^{4}}.
 \label{eq:U_second_general}
\end{equation}

For the metric function (\ref{eq:Fdimensionless}),
\begin{equation}
 2F(x)-x^{2}F''(x)
 =
 2\left[
 1+3\eta
 -
 \left(\eta+\frac{3}{2}\eta^{2}\right)x
 \right].
 \label{eq:stability_general_eta}
\end{equation}
Evaluating this expression at the physical branch
(\ref{eq:xph_exact}) yields the remarkably simple result
\begin{equation}
  2F(x_{\rm ph})
 -
 x_{\rm ph}^{2}F''(x_{\rm ph})
 =2.
 \label{eq:stability_physical_exact}
\end{equation}
Consequently,
\begin{equation}
  \mathcal{U}''(x_{\rm ph})
 =
 -\frac{2}{x_{\rm ph}^{4}}<0.
 \label{eq:U_second_physical}
\end{equation}
The physical circular photon orbit is therefore always unstable
whenever it belongs to a regular static region. Remarkably, the
sign and magnitude of the combination governing its stability are
independent of both $\eta$ and $\lambda$.

For completeness, the formal auxiliary branch gives instead
\begin{equation}
 2F(x_{u})-x_{u}^{2}F''(x_{u})=-2,
\end{equation}
and hence
\begin{equation}
 \mathcal{U}''(x_{u})
 =
 \frac{2}{x_{u}^{4}}>0.
 \label{eq:U_second_auxiliary}
\end{equation}
Thus, viewed solely as a solution of the null-geodesic equations of
the physical metric, the auxiliary branch would correspond to a
stable circular null orbit. The Palatini-curvature analysis of
Sec.~\ref{subsec:palatini_regularity}, however, shows that this branch
coincides with an independent-connection singularity whenever
$F(x_{u})\neq0$, and it is therefore excluded from the regular
physical exterior.

\subsection{Existence in the static region}
\label{subsec:photon_admissibility}

A positive photon-sphere radius and local instability are not
sufficient to guarantee a physically observable photon sphere.
The orbit must also lie within the relevant connected static region.
Evaluating the metric function at Eq.~(\ref{eq:xph_exact}) gives
\begin{equation}
 F(x_{\rm ph})
 =
 \frac{1-3\eta}{3}
 -
 \frac{12\lambda}{(2+3\eta)^{2}}.
 \label{eq:F_photon}
\end{equation}
Therefore, the static-region condition
$F(x_{\rm ph})>0$ can be written as
\begin{equation}
  (1-3\eta)(2+3\eta)^{2}-36\lambda>0.
 \label{eq:photon_static_condition}
\end{equation}
Equivalently,
\begin{equation}
  4-27\eta^{2}-27\eta^{3}-36\lambda>0.
 \label{eq:photon_static_condition_expanded}
\end{equation}

The physically admissible photon-sphere parameter space must
therefore satisfy at least
\begin{equation}
 \eta>-\frac{2}{3},
 \qquad
 F(x_{\rm ph})>0,
 \label{eq:minimum_photon_conditions}
\end{equation}
together with the requirement that $x_{\rm ph}$ belong to the
appropriate exterior static region determined by the horizon
structure discussed in Sec.~\ref{subsec:horizons}. For an AdS
configuration with a single event horizon $x_{+}$ this requires
\begin{equation}
 x_{\rm ph}>x_{+},
 \label{eq:ph_outside_horizon_ads}
\end{equation}
whereas in a de Sitter static patch one requires
\begin{equation}
 x_{+}<x_{\rm ph}<x_{c}.
 \label{eq:ph_between_horizons}
\end{equation}

As a useful special case, for $\lambda=0$,
Eq.~(\ref{eq:photon_static_condition}) becomes
\begin{equation}
 (1-3\eta)(2+3\eta)^{2}>0.
\end{equation}
Combining this with $\eta>-2/3$ gives
\begin{equation}
 -\frac{2}{3}<\eta<\frac{1}{3}.
 \label{eq:eta_flat_static}
\end{equation}
This condition refers only to the existence of the photon orbit at
the level of the physical metric. In the AdS sector, imposing the
Palatini-connection regularity condition derived in
Sec.~\ref{subsec:palatini_regularity} further restricts the globally
admissible branch to Eq.~\eqref{eq:eta_AdS_regular}. For
$-2/3<\eta\leq0$ and $\lambda<0$, the photon sphere automatically
lies in the static exterior of the unique positive black-hole horizon.

\subsection{Schwarzschild--(A)dS limit}
\label{subsec:photon_limits}

The following checks use the metric limits defined in
Sec.~\ref{subsec:limits}.

Setting $\eta=0$ immediately gives
\begin{equation}
 x_{\rm ph}=3,
 \qquad
 r_{\rm ph}=3M,
 \label{eq:rph_SdS}
\end{equation}
independently of $\lambda$, reproducing the standard
Schwarzschild--(A)dS photon-sphere radius.

At the photon sphere,
\begin{equation}
 F(3)=\frac{1}{3}-3\lambda,
\end{equation}
so the static-region condition becomes
\begin{equation}
 1-9\lambda>0.
 \label{eq:SdS_photon_condition}
\end{equation}
In the de Sitter case, this is consistent with the usual bound
associated with the Schwarzschild--de Sitter static region, while
for $\lambda<0$ it is automatically satisfied.

Their optical implications are examined below.

\section{Critical impact parameter and black-hole shadow}
\label{sec:shadow}

The photon sphere of Sec.~\ref{sec:photon_sphere} fixes the critical
impact parameter; the angular shadow radius additionally depends on the
static observer position.

\subsection{Critical impact parameter}
\label{subsec:critical_impact}

For a circular null orbit, the first condition in
Eq.~(\ref{eq:circular_condition_1}) gives
\begin{equation}
 E^{2}
 =
 \frac{L^{2}}{r_{\rm ph}^{2}}f(r_{\rm ph}).
\end{equation}
Hence, the critical impact parameter
\begin{equation}
 b_{c}\equiv\frac{L}{E}
\end{equation}
is given by
\begin{equation}
  b_{c}^{2}
 =
 \frac{r_{\rm ph}^{2}}{f(r_{\rm ph})}.
 \label{eq:bc_general}
\end{equation}
Introducing
\begin{equation}
 \beta_{c}\equiv\frac{b_{c}}{M},
\end{equation}
one equivalently obtains
\begin{equation}
 \beta_{c}^{2}
 =
 \frac{x_{\rm ph}^{2}}{F(x_{\rm ph})}.
 \label{eq:beta_general}
\end{equation}

Using Eqs.~(\ref{eq:xph_exact}) and
(\ref{eq:F_photon}), this expression becomes
\begin{equation}
 \beta_{c}^{2}
 =
 \frac{108}
 {(1-3\eta)(2+3\eta)^{2}-36\lambda}.
 \label{eq:beta_intermediate}
\end{equation}
Therefore,
\begin{equation}
  \frac{b_{c}}{M}
 =
 \beta_{c}
 =
 \frac{6\sqrt{3}}
 {\sqrt{
 (1-3\eta)(2+3\eta)^{2}-36\lambda
 }}.
 \label{eq:bc_exact_factorized}
\end{equation}
Expanding the denominator gives the equivalent compact form
\begin{equation}
  \beta_{c}
 =
 \frac{6\sqrt{3}}
 {\sqrt{
 4-36\lambda-27\eta^{2}-27\eta^{3}
 }}.
 \label{eq:bc_exact}
\end{equation}

The same combination appearing in the denominator of
Eq.~(\ref{eq:bc_exact}) also determines whether the photon sphere
belongs to the static region; cf.
Eq.~(\ref{eq:photon_static_condition_expanded}). Thus, a real
critical impact parameter requires
\begin{equation}
 4-36\lambda-27\eta^{2}-27\eta^{3}>0.
 \label{eq:bc_reality}
\end{equation}

At fixed $\lambda$, the expansion of the critical impact parameter
around $\eta=0$ is
\begin{equation}
 \beta_{c}
 =
 \frac{3\sqrt{3}}{\sqrt{1-9\lambda}}
 \left[
 1+
 \frac{27}{8(1-9\lambda)}\eta^{2}
 +\mathcal{O}(\eta^{3})
 \right].
 \label{eq:bc_expansion}
\end{equation}
Consequently,
\begin{equation}
 \left.
 \frac{\partial\beta_{c}}{\partial\eta}
 \right|_{\eta=0}
 =0,
 \label{eq:bc_no_linear}
\end{equation}
even though
\begin{equation}
 \left.
 \frac{\partial x_{\rm ph}}{\partial\eta}
 \right|_{\eta=0}
 =-\frac{9}{2}.
\end{equation}
The cancellation is explained by
$\beta_c=3\sqrt3/\sqrt{1-9\lambda_{\rm eff}}$ and
$\lambda_{\rm eff}-\lambda=O(\eta^2)$; it is an inherited
conformal-optical property, rather than an independent theory signature.

This difference provides a useful distinction between the coordinate
location of the photon sphere and the critical optical scale
associated with it. In particular, a first-order displacement of
$r_{\rm ph}$ does not necessarily imply a first-order modification
of $b_{c}$.

The exact dependence on $\eta$ may also be obtained directly from
Eq.~(\ref{eq:bc_exact}),
\begin{equation}
 \frac{\partial\beta_{c}}{\partial\eta}
 =
 \frac{
 81\sqrt{3}\,\eta(2+3\eta)
 }
 {
 \left(
 4-36\lambda-27\eta^{2}-27\eta^{3}
 \right)^{3/2}
 }.
 \label{eq:bc_derivative}
\end{equation}
On the formal metric branch $\eta>-2/3$, the critical impact
parameter has a stationary point at $\eta=0$. In the globally regular
AdS domain \eqref{eq:eta_AdS_regular}, however, $\eta=0$ is the upper
boundary rather than an interior point. Since
$\partial\beta_{c}/\partial\eta<0$ for $-2/3<\eta<0$, the critical
impact parameter decreases monotonically as $\eta$ approaches zero
from below. The Schwarzschild--AdS value therefore constitutes the
minimum of $\beta_{c}$ within the Palatini-regular AdS branch.

\subsection{Angular shadow radius for a static observer}
\label{subsec:angular_shadow}

For a non-asymptotically flat geometry, the critical impact
parameter should not automatically be identified with the directly
observed shadow radius. A local description is obtained by
considering a static observer located at $r=r_{o}$ within a
connected static region, so that
\begin{equation}
 f(r_{o})>0.
\end{equation}

An orthonormal tetrad adapted to such an observer may be chosen as
\begin{equation}
 e_{(t)}
 =
 \frac{1}{\sqrt{f(r_{o})}}\partial_{t},
 \qquad
 e_{(r)}
 =
 \sqrt{f(r_{o})}\partial_{r},
 \qquad
 e_{(\phi)}
 =
 \frac{1}{r_{o}}\partial_{\phi},
 \label{eq:observer_tetrad}
\end{equation}
on the equatorial plane.

For a photon with conserved quantities $(E,L)$, the locally measured
temporal and azimuthal momentum components are
\begin{equation}
 p^{(t)}
 =
 \frac{E}{\sqrt{f(r_{o})}},
 \qquad
 p^{(\phi)}
 =
 \frac{L}{r_{o}}.
\end{equation}
If $\alpha$ denotes the angle between the photon direction and the
radial direction in the observer's local frame, then
\begin{equation}
 \sin\alpha
 =
 \frac{p^{(\phi)}}{p^{(t)}}
 =
 \frac{b\sqrt{f(r_{o})}}{r_{o}}.
 \label{eq:local_angle_general}
\end{equation}
The critical trajectory $b=b_c$ bounds the capture cone. We measure
its angular radius about the inward radial direction on the observer's
sky. Sky directions are opposite to the arriving photon momenta. Hence,
\begin{equation}
  \sin\alpha_{\rm sh}
 =
 \frac{b_{c}\sqrt{f(r_{o})}}{r_{o}}.
 \label{eq:shadow_angle_general}
\end{equation}
This expression is the vacuum specialization of the
general static, spherically symmetric angular-shadow
formula derived in Ref.~\cite{Perlick:2015Influence}.

Writing $a_o=\arcsin[b_c\sqrt{f(r_o)}/r_o]\in[0,\pi/2]$,
the angular branch is
\begin{equation}
\alpha_{\rm sh}=\begin{cases}
a_o,&r_o\geq r_{\rm ph},\\
\pi-a_o,&r_+<r_o<r_{\rm ph}.
\end{cases}
\label{eq:stage5_shadow_branch}
\end{equation}
Thus the capture cone covers more than half the sky for a static
observer inside the photon sphere. The plots and small-deformation
angular comparisons below use observers strictly outside it.
The sine relation alone cannot distinguish these two branches.

Identifying this geodesic capture cone with a visible dark shadow
requires an absorbing black hole and illumination of the complementary
directions. In AdS, the emission model and the boundary conditions
for returning light must be specified to predict an actual image.
Here we calculate the capture boundary; no intensity or radiative
transfer model is assumed.

In dimensionless form, with
\begin{equation}
 x_{o}\equiv\frac{r_{o}}{M},
\end{equation}
the angular shadow radius becomes
\begin{equation}
  \sin\alpha_{\rm sh}
 =
 \frac{\beta_{c}\sqrt{F(x_{o})}}{x_{o}}.
 \label{eq:shadow_dimensionless}
\end{equation}
Using Eq.~(\ref{eq:bc_exact}), we obtain the exact expression
\begin{equation}
  \sin\alpha_{\rm sh}
 =
 \frac{
 6\sqrt{3F(x_{o})}
 }
 {
 x_{o}
 \sqrt{
 4-36\lambda-27\eta^{2}-27\eta^{3}
 }
 }.
 \label{eq:shadow_exact}
\end{equation}

Unlike the critical impact parameter, the finite-distance angular
shadow generally contains a correction linear in $\eta$ through
the local metric function $F(x_{o})$. To see this explicitly, write
\begin{equation}
 F(x_{o})
 =
 F_{0}(x_{o})
 +(3-x_{o})\eta
 -\frac{3}{2}x_{o}\eta^{2},
 \label{eq:Fobserver_expansion}
\end{equation}
where
\begin{equation}
 F_{0}(x_{o})
 =
 1-\frac{2}{x_{o}}
 -\frac{\lambda}{3}x_{o}^{2}.
 \label{eq:F0observer}
\end{equation}
To first order in $\eta$,
Eq.~(\ref{eq:shadow_exact}) therefore gives
\begin{equation}
 \sin\alpha_{\rm sh}
 =
 \left(\sin\alpha_{\rm sh}\right)_{0}
 \left[
 1+
 \frac{3-x_{o}}
 {2F_{0}(x_{o})}\eta
 +\mathcal{O}(\eta^{2})
 \right],
 \label{eq:shadow_first_order}
\end{equation}
with
\begin{equation}
 \left(\sin\alpha_{\rm sh}\right)_{0}
 =
 \frac{
 3\sqrt{3F_{0}(x_{o})}
 }
 {
 x_{o}\sqrt{1-9\lambda}
 }.
 \label{eq:shadow_zero_order}
\end{equation}

Thus, the cancellation of the linear deformation correction in
$b_{c}$ does not imply a corresponding cancellation in the shadow
angle measured by a finite-distance observer. The latter also
depends on the local gravitational redshift through $F(x_{o})$.

\subsection{Asymptotic interpretation}
\label{subsec:shadow_asymptotic}

In an asymptotically flat spacetime, a distant observer satisfies
$f(r_{o})\rightarrow1$, and for a small angular radius,
Eq.~(\ref{eq:shadow_angle_general}) gives
\begin{equation}
 \alpha_{\rm sh}
 \simeq
 \frac{b_{c}}{r_{o}}.
\end{equation}
In this particular limit, $b_{c}$ may be interpreted as the linear
shadow radius on an asymptotic observer's image plane.

The BI-$f(R)$ metric considered here is, however, not
generically asymptotically flat. In particular, the metric contains
both the cosmological term proportional to $r^{2}$ and a
deformation-dependent term linear in $r$. Consequently, an
identification of $b_{c}$ with an observer-independent shadow radius
at infinity is not generally appropriate. Equation
(\ref{eq:shadow_angle_general}) therefore provides the physically
relevant local characterization of the shadow for a static observer.

For the AdS sector, $\lambda<0$, the large-radius behavior of the
metric function is
\begin{equation}
 F(x_{o})
 \sim
 -\frac{\lambda}{3}x_{o}^{2},
 \qquad
 x_{o}\rightarrow\infty.
 \label{eq:F_ads_asymptotic}
\end{equation}
Substituting this result into Eq.~(\ref{eq:shadow_dimensionless})
yields the nonvanishing limiting capture-cone angle
\begin{equation}
  \alpha_{\rm sh}^{(\infty)}
 =
 \arcsin\left[
 \frac{6\sqrt{-\lambda}}
 {\sqrt{
 4-36\lambda-27\eta^{2}-27\eta^{3}
 }}
 \right].
 \label{eq:shadow_ads_angle_infinity}
\end{equation}
This is the limit of local measurements by finite-radius static
observers, not the measurement of a timelike observer located on
the AdS conformal boundary. Its interpretation as a dark image
retains the illumination qualifications above.

For $\eta<0$, this limit equals the Kottler capture angle at
$\rho_B=2M/|\eta|$, since
\begin{equation}
\frac{H(\rho_B)}{\rho_B^2}=-\frac\Lambda3.
\label{eq:stage3_boundary_angle}
\end{equation}
It must therefore not be compared with a Kottler observer taken
to its own infinity while keeping the endpoints otherwise fixed.

\begin{figure}[t]
\centering
\includegraphics[width=0.48\textwidth]{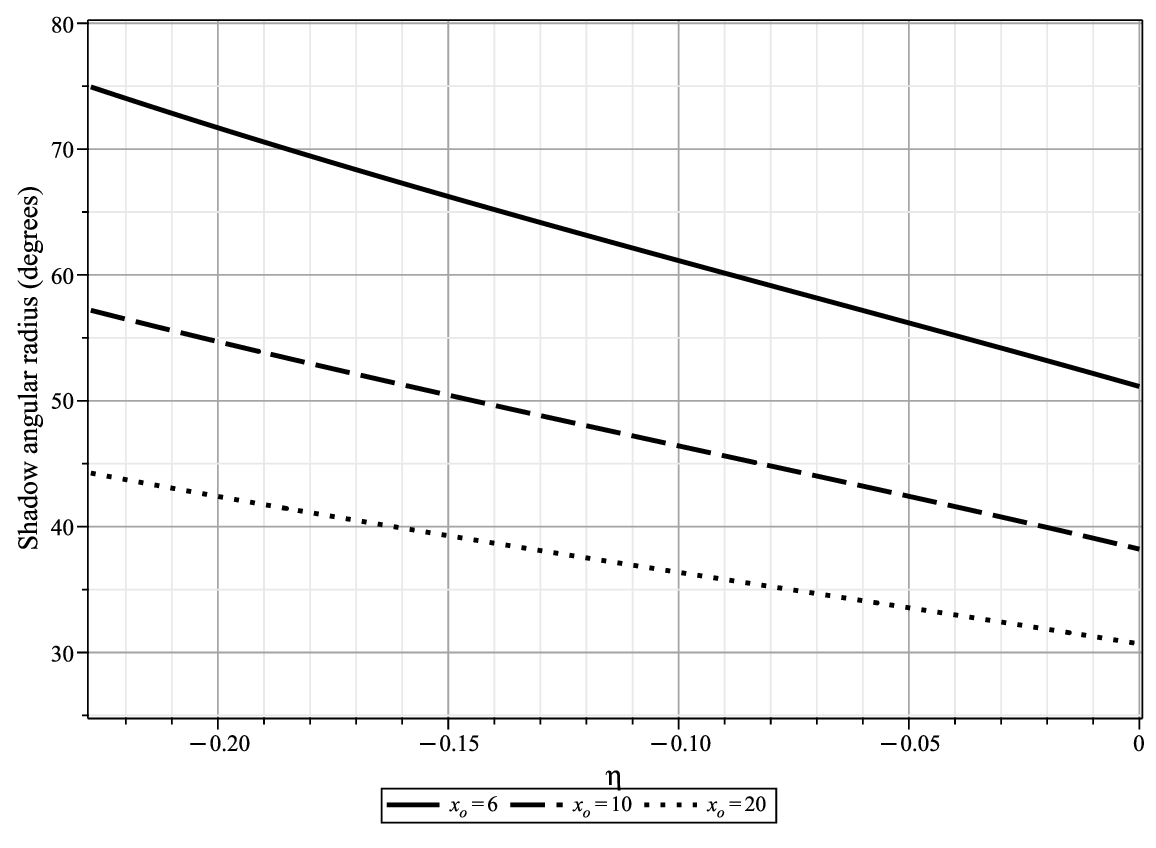}
\caption{Finite-distance angular shadow radius $\alpha_{\rm sh}$ as
a function of $\eta$ for $\lambda=-0.03$ and static observers at
$x_o=6$, $10$, and $20$, all outside the photon sphere. Only the
admissible interval $\eta_*<\eta\leq0$ is used, with
$\eta_*\simeq-0.227561$ fixed by $K=0$. The capture angle grows as $\eta$ becomes more
negative, while its angular size decreases with increasing observer
radius. In the AdS geometry it approaches a nonzero angular limit as
$x_o\rightarrow\infty$.}
\label{fig:shadow_finite}
\end{figure}

The dependence of the locally measured shadow on the deformation
parameter and on the observer position is illustrated in
Fig.~\ref{fig:shadow_finite}.

Thus, unlike the asymptotically flat case, the angular shadow of a
static observer does not vanish as the observer is moved to
arbitrarily large radius in the AdS geometry. This behavior is a
consequence of the AdS redshift factor and should not be interpreted
as a divergence of the critical impact parameter.

This distinction also implies that $b_{c}$ should primarily be
regarded as a critical geodesic parameter defined by the conserved
quantities associated with the chosen static coordinates, whereas
$\alpha_{\rm sh}$ is directly associated with the locally measured
photon direction.

\subsection{Schwarzschild--(A)dS limit}
\label{subsec:shadow_limits}

The following checks use the metric limits defined in
Sec.~\ref{subsec:limits}.

For $\eta=0$, Eq.~(\ref{eq:bc_exact}) reduces to
\begin{equation}
  \frac{b_{c}}{M}
 =
 \frac{3\sqrt{3}}
 {\sqrt{1-9\lambda}},
 \label{eq:bc_SdS}
\end{equation}
while
\begin{equation}
 x_{\rm ph}=3.
\end{equation}
Thus the cosmological constant leaves the coordinate photon-sphere
radius unchanged but modifies the corresponding critical impact
parameter.

In the Schwarzschild limit,
\begin{equation}
 \eta=0,
 \qquad
 \lambda=0,
\end{equation}
one recovers
\begin{equation}
 r_{\rm ph}=3M,
 \qquad
 b_{c}=3\sqrt{3}M.
 \label{eq:Sch_ph_bc}
\end{equation}
For a static observer in Schwarzschild spacetime,
Eq.~\eqref{eq:shadow_angle_general} reproduces the
classical escape-cone result of Synge
\cite{Synge:1966TheEscape},
\begin{equation}
 \sin\alpha_{\rm sh}
 =
 \frac{3\sqrt{3}M}{r_{o}}
 \sqrt{1-\frac{2M}{r_{o}}},
 \label{eq:Sch_shadow_angle}
\end{equation}
which approaches
$3\sqrt{3}M/r_{o}$ for $r_{o}\gg M$.
These sensitivities are compared in Sec.~\ref{subsec:optical_hierarchy}.

\section{Weak gravitational deflection}
\label{sec:weak}

Because the physical metric is generally non-asymptotically flat,
we use a finite-distance weak-deflection angle defined by local
source and receiver directions
\cite{Ishihara:2016Gravitational,Ono:2019TheEffects,Takizawa:2020Gravitational}.

\subsection{Finite-distance definition}
\label{subsec:finite_deflection}

Let the photon propagate from a source $S$, located at $r=r_{S}$,
to a receiver $R$, located at $r=r_{R}$, with both points belonging
to the same connected static region. Denoting by $\Psi_{S}$ and
$\Psi_{R}$ the angles between the photon direction and the outward
radial direction at the source and receiver, respectively, the
finite-distance deflection angle is defined as
\begin{equation}
  \hat{\alpha}
 =
 \Psi_{R}-\Psi_{S}+\phi_{RS},
 \label{eq:deflection_definition}
\end{equation}
where
\begin{equation}
 \phi_{RS}\equiv\phi_{R}-\phi_{S}.
\end{equation}
For the metric (\ref{eq:metric}), the local propagation angle
satisfies
\begin{equation}
 \sin\Psi
 =
 \frac{b\sqrt{f(r)}}{r}.
 \label{eq:Psi_general}
\end{equation}
Equation~(\ref{eq:deflection_definition}) is particularly suitable
for the present spacetime because it involves only local quantities
at finite radii and does not require an asymptotically Minkowskian
region.

To avoid confusion with the auxiliary function $u(r)$ introduced in
the underlying Palatini solution, we define the inverse dimensionless
radius
\begin{equation}
 w\equiv\frac{M}{r}=\frac{1}{x}.
 \label{eq:w_definition}
\end{equation}
The source and receiver positions are therefore
\begin{equation}
 w_{S}=\frac{M}{r_{S}},
 \qquad
 w_{R}=\frac{M}{r_{R}}.
\end{equation}
In terms of the dimensionless impact parameter
$\beta=b/M$, Eq.~(\ref{eq:Psi_general}) becomes
\begin{equation}
 \sin\Psi
 =
 \beta w
 \sqrt{F(1/w)}.
 \label{eq:Psi_dimensionless}
\end{equation}

\subsection{Exact orbit equation}
\label{subsec:weak_orbit}

Using Eq.~(\ref{eq:orbit_x_explicit}) together with $w=1/x$, the
null orbit equation can be written exactly as
\begin{equation}
 \left(\frac{dw}{d\phi}\right)^{2}
 =
 \mathcal{P}(w),
 \label{eq:w_orbit}
\end{equation}
where
\begin{equation}
  \mathcal{P}(w)
 =
 \frac{1}{\beta^{2}}
 +\frac{\lambda}{3}
 -(1+3\eta)w^{2}
 +\left(\eta+\frac{3}{2}\eta^{2}\right)w
 +2w^{3}.
 \label{eq:P_w}
\end{equation}
If $w_{0}=M/r_{0}$ denotes the inverse radius of closest approach,
then
\begin{equation}
 \mathcal{P}(w_{0})=0.
 \label{eq:w0_condition}
\end{equation}
For a trajectory possessing a single radial turning point,
the coordinate separation between source and receiver is
\begin{equation}
 \phi_{RS}
 =
 \int_{w_{R}}^{w_{0}}
 \frac{dw}{\sqrt{\mathcal{P}(w)}}
 +
 \int_{w_{S}}^{w_{0}}
 \frac{dw}{\sqrt{\mathcal{P}(w)}}.
 \label{eq:phiRS_integral}
\end{equation}
Equations~(\ref{eq:deflection_definition}),
(\ref{eq:Psi_dimensionless}), and
(\ref{eq:phiRS_integral}) provide an exact finite-distance
representation of the bending angle.

An important feature of Eq.~(\ref{eq:P_w}) is that $\lambda$ enters
only through an additive constant. Consequently, differentiation
of the orbit equation gives
\begin{equation}
 \frac{d^{2}w}{d\phi^{2}}
 +(1+3\eta)w
 =
 \frac{1}{2}
 \left(\eta+\frac{3}{2}\eta^{2}\right)
 +3w^{2},
 \label{eq:orbit_second_order}
\end{equation}
so that the cosmological constant does not appear explicitly in the
local second-order orbit equation. As in the Kottler spacetime,
however, this does not imply that $\lambda$ is absent from the
observable finite-distance deflection angle, since it enters both
the first integral and the locally measured angles.

The connection with Kottler is exact at the first-integral level.
With $z=w-\eta/2=M/\rho$, Eq.~\eqref{eq:P_w} becomes
\begin{equation}
\left(\frac{dz}{d\phi}\right)^2
=\frac1{\beta^2}+\frac{\lambda_{\rm eff}}3-z^2+2z^3.
\label{eq:stage3_orbit_shift}
\end{equation}
The shifted endpoints are $z_i=w_i-\eta/2$, rather than $w_i$.
This provides an independent route to the orbit and finite-distance
angle; retaining the endpoint mapping is essential when comparing
deformation sensitivities.

\subsection{Weak-field domain}
\label{subsec:weak_domain}

The weak-field approximation must be imposed on the entire portion
of the photon trajectory connecting the source and receiver. From
Eq.~(\ref{eq:Fdimensionless}), the relevant conditions are
\begin{equation}
\begin{gathered}
2/x\ll1,\qquad |3\eta|\ll1,\\
|\eta+3\eta^2/2|x\ll1,\qquad |\lambda|x^2\ll1.
\end{gathered}
\label{eq:weak_conditions_x}
\end{equation}
Equivalently, in terms of $w=1/x$,
\begin{equation}
 w\ll1,
 \qquad
 |\eta|\ll1,
 \qquad
 \frac{
 \left|\eta+\frac{3}{2}\eta^{2}\right|
 }{w}\ll1,
 \qquad
 \frac{|\lambda|}{w^{2}}\ll1.
 \label{eq:weak_conditions_w}
\end{equation}
Near the point of closest approach, where $w_{0}\sim1/\beta$, these
conditions imply, approximately,
\begin{equation}
  \frac{1}{\beta}\ll1,
 \qquad
 |\eta|\beta\ll1,
 \qquad
 |\lambda|\beta^{2}\ll1.
 \label{eq:weak_conditions_beta}
\end{equation}
The condition $|\eta|\beta\ll1$ is particularly important. Even
when $|\eta|\ll1$, the term linear in $r$ eventually becomes large
at sufficiently large radius. The weak-field expansion is therefore
a finite-domain approximation, and the formal limit
$r_{S},r_{R}\rightarrow\infty$ is not generally meaningful.

\subsection{Second-order finite-distance weak deflection}
\label{subsec:weak_eta}

To identify the leading effect of the deformation, we expand the
metric function for $|\eta|\ll1$,
\begin{equation}
 f(r)
 =
 1-\frac{2M}{r}
 -\frac{\Lambda r^{2}}{3}
 +3\eta
 -\frac{\eta}{M}r
 +\mathcal{O}(\eta^{2}).
 \label{eq:f_weak_eta}
\end{equation}
It is useful to introduce
\begin{equation}
 \gamma_{\eta}\equiv-\frac{\eta}{M},
 \label{eq:gamma_eta}
\end{equation}
so that
\begin{equation}
 f(r)
 =
 1-3M\gamma_{\eta}
 -\frac{2M}{r}
 +\gamma_{\eta}r
 -\frac{\Lambda r^{2}}{3}
 +\mathcal{O}(\eta^{2}).
 \label{eq:f_weyl_form}
\end{equation}
This is the first-order expansion of the exact metric-level
identification \eqref{eq:stage3_MK_parameters}; the exact
Mannheim--Kazanas coefficient is
$\gamma=-\eta(1+3\eta/2)/M$.
It does not identify the two gravitational actions. The
finite-distance expansion can be compared with existing
Mannheim--Kazanas lensing analyses
\cite{Ishihara:2016Gravitational,Lim:2017Exact,Ono:2019TheEffects}.

For compactness, we define
\begin{equation}
 s_{i}\equiv\frac{b}{r_{i}}
 =\beta w_{i},
 \qquad
 \mu_{i}\equiv\sqrt{1-s_{i}^{2}},
 \qquad
 i=S,R.
 \label{eq:finite_distance_variables}
\end{equation}
We use a common order counting,
\begin{equation}
 h\equiv\frac{M}{b}=\beta^{-1},\qquad
 g\equiv\eta\beta,\qquad \ell\equiv\Lambda b^2=\lambda\beta^2,
 \label{eq:stage5_counting}
\end{equation}
with $h,g,\ell=O(\delta)$ and fixed $s_i$ in a compact subset of
$(0,1)$. Thus $\eta=hg$ is second order. The endpoint conditions
$|g|/s_i\ll1$ and $|\ell|/s_i^2\ll1$ must also hold; no uniform
limit $s_i\to0$ or $s_i\to1$ is implied. Define
\begin{align}
 A(s)&=\frac{15}{4}\arccos s+
       \frac{s(15-7s^2)}{4\sqrt{1-s^2}},\\
 C(s)&=\frac{-2s^4+s^2-1}{72s^3\sqrt{1-s^2}}.
 \label{eq:stage5_endpoint_functions}
\end{align}
A consistent expansion through total degree two is
\begin{align}
\hat\alpha=\sum_{i=S,R}\Bigg[&2h\mu_i-\frac{\ell\mu_i}{6s_i}
+h^2A(s_i)+hg\frac{s_i}{\mu_i}
\nonumber\\
&+\frac{h\ell}{6\mu_i}-\frac{g^2\mu_i}{8s_i}
-\frac{g\ell}{12s_i^2\mu_i}+\ell^2C(s_i)\Bigg]
+O(\delta^3).
\label{eq:deflection_weak_main}
\end{align}
In particular, retaining $M\Lambda$ or $\eta$ while omitting the
$h^2$, $g^2$, $g\ell$, and $\ell^2$ terms would not give the complete
second-order result under this counting.

This expression follows directly from the exact conformal map.
With $\zeta=b/\rho$ and $\ell_{\rm eff}=\Lambda_{\rm eff}b^2$, the endpoints and
cosmological parameter obey
\begin{equation}
 \zeta_i=s_i-g/2,\qquad
 \ell_{\rm eff}=\ell+\frac34g^2(1+hg).
 \label{eq:stage5_weak_map}
\end{equation}
Let $j=1+\ell_{\rm eff}/3$, $h'=h\sqrt j$, and
$s'_i=\zeta_i/\sqrt j$.
The Kottler coordinate orbit is the Schwarzschild orbit with
parameters $(h',s'_i)$. For one endpoint, its bending contribution
through second order is $2h'\sqrt{1-s_i'^2}+h'^2A(s'_i)$.
To obtain the Kottler local-angle definition, add
\begin{equation}
\begin{split}
&\arcsin\sqrt{\zeta_i^2-2h\zeta_i^3-\ell_{\rm eff}/3}\\
&\quad-\arcsin\!\left[s'_i\sqrt{1-2h's'_i}\right].
\end{split}
\label{eq:stage5_local_conversion}
\end{equation}
Expanding these expressions and Eq.~\eqref{eq:stage5_weak_map}
yields Eq.~\eqref{eq:deflection_weak_main}, including the pure and
mixed second-order terms.

The coefficient linear in $\eta$ at vanishing cosmological
parameter, to leading order in $h$, remains
\begin{equation}
 \delta\hat\alpha_{\eta}
 =\eta\left(\frac{s_R}{\mu_R}+\frac{s_S}{\mu_S}\right).
 \label{eq:deflection_eta}
\end{equation}
This denotes the $hg$ term, not the entire deformation correction
at nonzero $\ell$: Eq.~\eqref{eq:deflection_weak_main} also contains
$g^2$ and $g\ell$. There is no term of order $g$ alone. The
coordinate and local-angle contributions from the linear potential
cancel at that order; the surviving $hg$ term comes from shifting
the endpoints in the leading Schwarzschild contribution.

For numerical verification, we evaluate the exact mapped orbit with
its turning-point singularity removed and compare it with the
expansion. For fixed endpoint positions \(s_S=0.2\) and \(s_R=0.35\), we consider the parameter scaling \((h,g,\ell)=t(0.1,-0.03,-0.01)\). The signed differences between the exact and second-order results are \(4.41480\times10^{-5}\), \(5.40652\times10^{-6}\), \(6.69040\times10^{-7}\), and \(8.32132\times10^{-8}\) for \(t=0.1,0.05,0.025,0.0125\), respectively. Their approximately eightfold reduction
on halving $t$ supports the cubic remainder. These configurations
satisfy $\eta<0$ and $\Lambda_{\rm eff}<0$. The accompanying script
also tests the individual mass, deformation, cosmological, and mixed
sectors as formal metric checks; those isolated sectors need not
belong to the selected admissible vacuum branch.
In particular, $\ell=0$ with nonzero $\eta\in(-2/3,0)$
gives $K=3\eta^2(1+\eta)>0$ and lies outside the selected
$\xi<0$, $K<0$ branch. Such isolated sectors test expansion
coefficients only; they are not additional admissible backgrounds.

\subsection{Far but finite source and receiver}
\label{subsec:far_finite}

Consider now source and receiver distances satisfying
\begin{equation}
 s_{S}\ll1,
 \qquad
 s_{R}\ll1,
 \label{eq:far_finite_condition}
\end{equation}
while remaining inside the weak-field domain
(\ref{eq:weak_conditions_x}). Expanding
\begin{equation}
 \mu_{i}
 =
 1-\frac{s_{i}^{2}}{2}
 +\mathcal{O}(s_{i}^{4}),
\end{equation}
the leading, total-degree-one part of Eq.~\eqref{eq:deflection_weak_main}
gives
\begin{equation}
 \hat\alpha=\frac4\beta-\frac{\lambda\beta}{6}
 \left(\frac1{w_R}+\frac1{w_S}\right)
 +O(hs_i^2,\ell s_i)+O(\delta^2).
 \label{eq:deflection_far}
\end{equation}
In dimensional quantities, the displayed terms are
\begin{equation}
 \hat\alpha\simeq\frac{4M}{b}
 -\frac{\Lambda b}{6}(r_R+r_S).
 \label{eq:deflection_far_dimensional}
\end{equation}
The complete second-order terms are given by
Eq.~\eqref{eq:deflection_weak_main}; in particular the leading
$hg$ contribution below must not be interpreted as a complete
second-order far-distance approximation.

Equation~(\ref{eq:deflection_far_dimensional}) should not be
interpreted by subsequently taking $r_{S}$ and $r_{R}$ to infinity.
The approximation is valid only while
\begin{equation}
 \frac{|\eta|r_{S,R}}{M}\ll1,
 \qquad
 |\Lambda|r_{S,R}^{2}\ll1.
 \label{eq:far_domain_restriction}
\end{equation}
Within this finite domain, the $hg$ component decreases as the
source and receiver are moved farther from the lens:
\begin{equation}
 \delta\hat{\alpha}_{\eta}
 \simeq
 \eta b
 \left(
 \frac{1}{r_{R}}+\frac{1}{r_{S}}
 \right).
 \label{eq:eta_far}
\end{equation}

This behavior contrasts with the photon-sphere result obtained in
Sec.~\ref{sec:photon_sphere}. The photon-sphere radius possesses a
linear deformation,
\begin{equation}
 \frac{r_{\rm ph}}{M}
 =
 3-\frac{9}{2}\eta
 +\mathcal{O}(\eta^{2}),
\end{equation}
whereas the $hg$ weak-deflection term is a finite-distance effect.
The mixed $g\ell$ term has a different endpoint dependence, and
no infinite-distance conclusion follows from this expansion.

\subsection{Schwarzschild and Schwarzschild--(A)dS limits}
\label{subsec:weak_limits}

For $\eta=0$ (so $g=0$), the complete second-order
Schwarzschild--(A)dS specialization is
\begin{equation}
\begin{split}
\hat\alpha_{\rm S(A)dS}=\sum_{i=S,R}\Bigg[&2h\mu_i
-\frac{\ell\mu_i}{6s_i}+h^2A(s_i)\\
&+\frac{h\ell}{6\mu_i}+\ell^2C(s_i)\Bigg]+O(\delta^3).
\end{split}
\label{eq:deflection_SdS}
\end{equation}
For $\lambda=0$ as well, one obtains
\begin{equation}
 \hat{\alpha}_{\rm Sch}
 =
 \frac{2}{\beta}
 \left(
 \sqrt{1-\beta^{2}w_{R}^{2}}
 +
 \sqrt{1-\beta^{2}w_{S}^{2}}
 \right)
 +\mathcal{O}(\beta^{-2}),
 \label{eq:deflection_Sch_finite}
\end{equation}
and the usual Schwarzschild weak-deflection result
\begin{equation}
  \hat{\alpha}_{\rm Sch}
 \rightarrow
 \frac{4M}{b}
 \label{eq:deflection_Sch_infinity}
\end{equation}
is recovered in the asymptotically flat infinite-distance limit.
This is a formal metric benchmark in the sense specified in
Sec.~\ref{subsec:limits}. The finite-endpoint interpretation is
discussed in Sec.~\ref{subsec:stage3_scope}.

\section{Strong gravitational deflection}
\label{sec:strong}

Near a nondegenerate unstable photon orbit, deflection diverges
logarithmically \cite{Bozza:2002Gravitational,Bozza:2007Strong}.
We formulate the expansion at finite source and receiver radii:
the logarithmic coefficient is local, while the regular term also
depends on the endpoints.

\subsection{Strong-deflection expansion}
\label{subsec:strong_expansion}

Let
\begin{equation}
 \beta\equiv\frac{b}{M}
\end{equation}
denote the dimensionless impact parameter and
$\beta_{c}$ its critical value given by
Eq.~(\ref{eq:bc_exact}). For a photon approaching the critical
trajectory from the scattering side, we write
\begin{equation}
 \beta
 =
 \beta_{c}(1+\varepsilon),
 \qquad
 0<\varepsilon\ll1.
 \label{eq:epsilon_strong}
\end{equation}
The strong-deflection angle has the general logarithmic form
\begin{equation}
\hat\alpha=-\bar a\ln\varepsilon+\bar b_{SR}
+O(\varepsilon\ln\varepsilon).
\label{eq:SDL_general}
\end{equation}
where $\bar{a}$ determines the strength of the logarithmic
divergence. The quantity $\bar{b}_{SR}$ denotes the regular
finite-distance contribution for a source $S$ and receiver $R$.
Here both endpoints are static, lie strictly outside the photon
sphere, and are held fixed as $\varepsilon\to0^+$. The scattering
ray must reach both endpoints: $r_0<\min(r_S,r_R)$ and
$b^2f(r_i)/r_i^2<1$. The expansion is not asserted to be uniform
when an endpoint approaches the photon sphere together with the ray.

For a general static and spherically symmetric metric
\begin{equation}
 ds^{2}
 =
 -A(r)dt^{2}
 +B(r)dr^{2}
 +C(r)d\Omega^{2},
\end{equation}
the leading strong-deflection coefficient associated with a
nondegenerate unstable photon sphere is
\begin{equation}
 \bar{a}
 =
 \sqrt{
 \frac{
 2A_{\rm ph}B_{\rm ph}
 }{
 C_{\rm ph}''A_{\rm ph}
 -
 C_{\rm ph}A_{\rm ph}''
 }
 }.
 \label{eq:abar_general}
\end{equation}
Here the subscript ``ph'' denotes evaluation at $r=r_{\rm ph}$,
and primes denote derivatives with respect to $r$. For the present geometry,
\begin{equation}
 A(r)=f(r),
 \qquad
 B(r)=\frac{1}{f(r)},
 \qquad
 C(r)=r^{2},
\end{equation}
and therefore
\begin{equation}
 \bar{a}
 =
 \sqrt{
 \frac{2}{
 2f(r_{\rm ph})
 -
 r_{\rm ph}^{2}f''(r_{\rm ph})
 }}.
 \label{eq:abar_metric}
\end{equation}
Using the exact identity obtained in
Eq.~(\ref{eq:stability_physical_exact}),
\begin{equation}
 2f(r_{\rm ph})
 -
 r_{\rm ph}^{2}f''(r_{\rm ph})
 =2,
\end{equation}
we immediately find
\begin{equation}
 \bar{a}=1.
 \label{eq:abar_exact}
\end{equation}

Thus, although the BI-$f(R)$ deformation changes the
photon-sphere radius and the critical impact parameter, it does not
modify the coefficient governing the leading logarithmic divergence.
This result is exact and independent of both $\eta$ and $\lambda$.

\subsection{Critical radial polynomial}
\label{subsec:critical_polynomial}

The exact origin of the simplification in
Eq.~(\ref{eq:abar_exact}) can be seen directly from the radial orbit
equation. Recall from Eq.~(\ref{eq:P_w}) that
\begin{equation}
 \left(\frac{dw}{d\phi}\right)^{2}
 =
 \mathcal{P}(w;\beta),
\end{equation}
with
\begin{equation}
 \mathcal{P}(w;\beta)
 =
 \frac{1}{\beta^{2}}
 +\frac{\lambda}{3}
 -(1+3\eta)w^{2}
 +\left(\eta+\frac{3}{2}\eta^{2}\right)w
 +2w^{3}.
 \label{eq:Pstrong}
\end{equation}
The inverse photon-sphere radius is
\begin{equation}
 w_{\rm ph}
 =
 \frac{1}{x_{\rm ph}}
 =
 \frac{2+3\eta}{6}.
 \label{eq:wph}
\end{equation}

Upon substituting the exact critical impact parameter
(\ref{eq:bc_exact}), the radial polynomial factorizes as
\begin{equation}
  \mathcal{P}(w;\beta_{c})
 =
 \frac{
 \left(6w-2-3\eta\right)^{2}
 \left(6w+1-3\eta\right)
 }{108}.
 \label{eq:Pc_factor}
\end{equation}
The double root at
\begin{equation}
 w=w_{\rm ph}
\end{equation}
is the algebraic origin of the logarithmic divergence.

Introducing the shifted variable
\begin{equation}
 y\equiv w_{\rm ph}-w,
 \label{eq:y_strong}
\end{equation}
Eq.~(\ref{eq:Pc_factor}) reduces to the remarkably simple universal
form
\begin{equation}
  \mathcal{P}(w;\beta_{c})
 =
 y^{2}(1-2y).
 \label{eq:Pc_universal}
\end{equation}
All explicit dependence on both $\eta$ and $\lambda$ has disappeared.
This provides a direct explanation for the universality of
Eq.~(\ref{eq:abar_exact}).

The remaining simple root of the critical polynomial is
\begin{equation}
 w_{3}
 =
 \frac{3\eta-1}{6}.
 \label{eq:w3}
\end{equation}
For an endpoint outside the photon sphere,
$w_{i}<w_{\rm ph}$, the critical null trajectory can reach that
endpoint only if
\begin{equation}
 \mathcal{P}(w_{i};\beta_{c})\geq0,
\end{equation}
which requires
\begin{equation}
 w_{i}\geq w_{3}.
 \label{eq:endpoint_accessibility}
\end{equation}
For the Palatini-regular AdS branch
$-2/3<\eta\leq0$, one has $w_{3}<0$, and therefore
Eq.~\eqref{eq:endpoint_accessibility} imposes no additional
restriction on positive source or receiver radii. The case
$\eta>1/3$ belongs only to the formal extension of the metric
parameter space and is not used in the physical AdS analysis below.

\subsection{Finite-distance regular coefficient}
\label{subsec:bbar}

We now determine the regular term in
Eq.~(\ref{eq:SDL_general}). Let $w_{0}$ denote the inverse radius of
closest approach. Close to the photon sphere we define
\begin{equation}
 y_{0}\equiv w_{\rm ph}-w_{0}.
 \end{equation}
The turning-point condition
$\mathcal{P}(w_{0};\beta)=0$ gives
\begin{equation}
 y_{0}^{2}(1-2y_{0})
 =
 \frac{1}{\beta_{c}^{2}}
 -
 \frac{1}{\beta^{2}}.
 \label{eq:y0_exact}
\end{equation}
Using Eq.~(\ref{eq:epsilon_strong}), this yields
\begin{equation}
 y_{0}
 =
 \frac{\sqrt{2\varepsilon}}{\beta_{c}}
 +\frac{2\varepsilon}{\beta_c^2}
 +\mathcal{O}(\varepsilon^{3/2}).
 \label{eq:y0_epsilon}
\end{equation}

For each endpoint $i=S,R$, define
\begin{equation}
 y_{i}
 =
 w_{\rm ph}-w_{i},
 \label{eq:yi}
\end{equation}
and
\begin{equation}
 q_{i}
 \equiv
 \sqrt{1-2y_{i}}
 =
 \sqrt{
 2w_{i}+\frac{1-3\eta}{3}
 }.
 \label{eq:qi}
\end{equation}
For a fixed endpoint strictly outside the photon sphere and away
from the remaining root, $0<y_i<1/2$, so $0<q_i<1$.
The positive-radius endpoints of the chosen admissible branch
satisfy these inequalities.

The coordinate angular contribution from one side of the orbit is
\begin{equation}
 I_{i}(\beta)
 =
 \int_{w_{i}}^{w_{0}}
 \frac{dw}{
 \sqrt{\mathcal{P}(w;\beta)}
 }.
 \label{eq:Ii_strong}
\end{equation}
Using the factorization (\ref{eq:Pc_universal}) and matching the
near-turning-point region to the critical integral, one obtains
\begin{equation}
 I_{i}(\beta)
 =
 -\ln y_{0}
 +
 \ln\left[
 4\frac{1-q_{i}}{1+q_{i}}
 \right]
 +y_0
 +
 \mathcal{O}
 \left(
 y_0^2\ln y_0
 \right).
 \label{eq:Ii_expansion}
\end{equation}
Writing $d=\sqrt{2\varepsilon}/\beta_c$, Eq.~\eqref{eq:y0_epsilon}
gives $y_0=d+d^2+O(d^3)$ and hence
$-\ln y_0+y_0=-\ln d+O(d^2)$. Thus the terms of order
$\sqrt{\varepsilon}$ cancel when the integral is expressed in
terms of $\varepsilon$.
Consequently, the total coordinate separation satisfies
\begin{equation}
 \phi_{RS}
 =
 -\ln\varepsilon
 +
 \ln\left[
 8\beta_{c}^{2}
 \frac{1-q_{R}}{1+q_{R}}
 \frac{1-q_{S}}{1+q_{S}}
 \right]
 +
 \mathcal{O}
 \left(
 \varepsilon\ln\varepsilon
 \right).
 \label{eq:phiRS_strong}
\end{equation}

The locally measured acute angle at each endpoint, evaluated on the
critical trajectory, is
\begin{equation}
 \psi_{i}^{c}
 =
 \arcsin\left[
 \beta_{c}w_{i}
 \sqrt{F(1/w_{i})}
 \right],
 \qquad i=S,R.
 \label{eq:psi_critical}
\end{equation}
For a scattering trajectory, the source angle with respect to the
outward radial direction is $\pi-\psi_{S}^{c}$, while the receiver
angle is $\psi_{R}^{c}$. Hence the finite-distance bending angle is
\begin{equation}
 \hat{\alpha}
 =
 \phi_{RS}
 +\psi_{R}^{c}
 +\psi_{S}^{c}
 -\pi
 +\mathcal{O}(\varepsilon).
 \label{eq:alpha_strong_local}
\end{equation}

Comparison with Eq.~(\ref{eq:SDL_general}) gives the exact
finite-distance regular coefficient
\begin{equation}
  \begin{aligned}
 \bar{b}_{SR}
 ={}&
 -\pi
 +\psi_{R}^{c}
 +\psi_{S}^{c}
 \\
 &+
 \ln\left[
 8\beta_{c}^{2}
 \frac{1-q_{R}}{1+q_{R}}
 \frac{1-q_{S}}{1+q_{S}}
 \right].
 \end{aligned}
 \label{eq:bbar_exact}
\end{equation}

Unlike $\bar{a}$, the regular coefficient therefore retains
dependence on the BI-$f(R)$ parameters, the cosmological
constant, and the positions of the source and receiver. The
dependence enters through $\beta_{c}$, the quantities $q_{S,R}$,
and the local critical angles $\psi_{S,R}^{c}$.

Equation~(\ref{eq:bbar_exact}) is particularly useful because no
unevaluated regular integral remains. The exact factorization of the
critical radial polynomial allows the finite-distance strong
deflection coefficient to be written entirely in closed analytical
form.

\subsection{Relation to the finite-distance Schwarzschild result}
\label{subsec:stage3_regular_comparison}

The closed regular coefficient can be traced to known
finite-distance Schwarzschild lensing, rather than interpreted as
an independent deformation effect. Put $z_i=M/\rho_i=w_i-\eta/2$,
$Q_i=(1-q_i)/(1+q_i)$, and $A=1-9\lambda_{\rm eff}$.
For endpoints outside the photon sphere, $0<z_i<1/3$ and
$q_i=\sqrt{1/3+2z_i}$. The coordinate constant in
Eqs.~(66)--(68) of Ref.~\cite{Bozza:2007Strong} can be written
\begin{equation}
\begin{split}
C_{\rm Sch}={}&5\ln6+\sum_{i=S,R}\left[
\ln(1-3z_i)\right.\\
&\left.\hspace{4em}-2\ln(3+\sqrt{3+18z_i})\right]\\
={}&\ln(216Q_RQ_S).
\end{split}
\label{eq:stage3_Sch_constant}
\end{equation}
Here $C_{\rm Sch}$ is the constant in the coordinate separation
$\Delta\phi$; the constant in $\Delta\phi-\pi$ is
$C_{\rm Sch}-\pi$. This coordinate deflection convention is
distinguished from the local-angle definition used here.

For Kottler, define an orbital parameter $\beta_{\rm orb}$ by
\begin{equation}
\beta_{\rm orb}^{-2}=\beta^{-2}+\lambda_{\rm eff}/3.
\label{eq:stage3_orbital_b}
\end{equation}
Its critical value is $\sqrt{27}$; with
$\varepsilon=\beta/\beta_c-1$, the corresponding Schwarzschild
expansion parameter satisfies
\begin{equation}
\varepsilon_{\rm orb}=A\varepsilon+O(\varepsilon^2),
\qquad \beta_c^2=27/A.
\label{eq:stage3_epsilon_map}
\end{equation}
The coordinate constant is therefore
\begin{equation}
C_{\rm Sch}-\ln A=\ln(8\beta_c^2Q_RQ_S).
\label{eq:stage3_constant_map}
\end{equation}
Adding $\psi_R^c+\psi_S^c-\pi$ recovers
Eq.~\eqref{eq:bbar_exact}. Finite-distance strong-deflection
formulations and local-angle corrections predate this application
\cite{Bozza:2007Strong,Ishihara:2017StrongFinite}.
The present expression is a closed representation in the
Palatini-admissible variables and endpoint domain; no priority
claim is made for a new strong-deflection law.

\subsection{Numerical validation of the strong-deflection expansion}
\label{subsec:strong_numerical_validation}

As an independent check of Eqs.~(\ref{eq:abar_exact}) and
(\ref{eq:bbar_exact}), we numerically evaluate the exact
finite-distance null-geodesic integral for the representative
Palatini-regular configuration
\begin{equation}
 \eta=-0.10,
 \qquad
 \lambda=-0.03,
 \qquad
 x_{R}=x_{S}=10.
 \label{eq:SDL_test_parameters}
\end{equation}
For this choice,
\begin{equation}
 x_{\rm ph}=3.5294117647,
 \qquad
 \beta_{c}=4.7252395905,
\end{equation}
and the analytical finite-distance coefficient is
\begin{equation}
 \bar b_{SR}=-0.684543921827.
\end{equation}
We parameterize the near-critical trajectories by
\begin{equation}
 \varepsilon
 =
 \frac{\beta}{\beta_{c}}-1>0
\end{equation}
and compare the exact bending angle with
\begin{equation}
 \hat\alpha_{\rm SDL}
 =
 -\ln\varepsilon+\bar b_{SR}.
\end{equation}
The results are summarized in
Table~\ref{tab:SDL_validation}.

For reproducibility, the turning point is obtained by bisection of
Eq.~\eqref{eq:y0_exact} on $0<y_0<1/3$. Setting
$y=y_0+t^2$ removes the integration singularity and gives
\begin{equation}
I_i=2\int_0^{\sqrt{y_i-y_0}}
\frac{dt}{\sqrt{2y_0-6y_0^2+(1-6y_0)t^2-2t^4}}.
\label{eq:stage4_regular_quadrature}
\end{equation}
We use 60-decimal-digit arithmetic, evaluate the endpoint angles
at the actual $\beta$ in the exact result, and compare with the
critical-angle expression in $\hat\alpha_{\rm SDL}$. An elliptic-integral
evaluation independently reproduces each angular integral to
absolute error below $10^{-48}$. Repeating the closest-ray
calculation at 90 digits changes the bending angle by less than
$10^{-45}$. The accompanying Python script specifies the root
selection, quadrature, precision, and endpoint checks.

\begin{table}[t]
\caption{Numerical validation of the finite-distance strong-deflection
expansion for $\eta=-0.10$, $\lambda=-0.03$, and $x_R=x_S=10$.
The difference $\Delta\alpha\equiv
\hat\alpha_{\rm exact}-\hat\alpha_{\rm SDL}$ decreases rapidly as the
critical trajectory is approached.}
\label{tab:SDL_validation}
\begin{ruledtabular}
\begin{tabular}{cccc}
$\varepsilon$ & $w_{0}$ & $\hat\alpha_{\rm exact}$ & $\Delta\alpha$ \\
\hline
$10^{-2}$ & 0.252672 & 3.942088 & $2.146\times10^{-2}$ \\
$10^{-3}$ & 0.273784 & 6.226145 & $2.934\times10^{-3}$ \\
$10^{-4}$ & 0.280332 & 8.526167 & $3.709\times10^{-4}$ \\
$10^{-5}$ & 0.282386 & 10.828426 & $4.482\times10^{-5}$ \\
$10^{-6}$ & 0.283034 & 13.130972 & $5.256\times10^{-6}$ \\
$10^{-7}$ & 0.283239 & 15.433552 & $6.029\times10^{-7}$ \\
$10^{-8}$ & 0.283303 & 17.736137 & $6.802\times10^{-8}$
\end{tabular}
\end{ruledtabular}
\end{table}

The numerical estimate
$\bar b_{SR}^{\rm num}=\hat\alpha_{\rm exact}+\ln\varepsilon$
converges to the analytical value in
Eq.~(\ref{eq:bbar_exact}); at $\varepsilon=10^{-6}$ one finds
\begin{equation}
 \bar b_{SR}^{\rm num}
 =-0.684538666268,
\end{equation}
which differs from the analytical result by only
$5.26\times10^{-6}$. An independent finite-difference extraction of
the logarithmic coefficient gives
\begin{equation}
 \bar a_{\rm num}
 =0.991953,
 \ 0.998887,
 \ 0.999858,
 \ 0.999983,
\end{equation}
for successive decade intervals from $\varepsilon=10^{-2}$ to
$10^{-6}$. For the final interval $10^{-7}$ to $10^{-8}$ the
estimate is $0.999999767706$, confirming
\begin{equation}
 \bar a_{\rm num}\rightarrow1.
\end{equation}

The numerical results are also consistent with the expected
$\mathcal{O}(\varepsilon|\ln\varepsilon|)$ remainder in
Eq.~(\ref{eq:SDL_general}). To examine this behavior, we
normalize the difference between the exact deflection angle
and its strong-deflection approximation by
$\varepsilon|\ln\varepsilon|$. The resulting ratios are
$0.4660$, $0.3804$, and $0.3693$ for
$\varepsilon=10^{-2},10^{-6},10^{-8}$, respectively.
Their approach toward values of order unity is consistent
with the predicted asymptotic scaling, although these
numerical results alone do not establish a rigorous
remainder bound.

We further test the strong-deflection expansion using
two configurations with unequal source and receiver radii:
$(\eta,\lambda,x_S,x_R)=(-0.2,-0.03,8,20)$ and
$(-0.5,-0.2,20,30)$. The corresponding finite-distance
regular coefficients are
$\bar b_{SR}=-0.986311350964$ and
$-3.289861518217$, respectively.
At $\varepsilon=10^{-8}$, the signed differences between
the exact and approximate deflection angles are
$5.2903\times10^{-8}$ and $-3.5254\times10^{-7}$.
Moreover, numerical estimates of the logarithmic
coefficient obtained from the final decade of the
sampled values give $\bar a=0.999999822500$ and
$1.000001432292$, in close agreement with the
analytical result $\bar a=1$.
These tests confirm the accuracy of the strong-deflection
approximation for the selected configurations, but do
not establish a uniform numerical error bound throughout
the admissible parameter domain.

\subsection{Schwarzschild consistency check}
\label{subsec:strong_Schwarzschild}

The Schwarzschild limit provides a stringent check of the preceding
analysis. Setting
\begin{equation}
 \eta=0,
 \qquad
 \lambda=0,
\end{equation}
gives
\begin{equation}
 w_{\rm ph}=\frac{1}{3},
 \qquad
 \beta_{c}=3\sqrt{3}.
\end{equation}
For asymptotically distant source and receiver,
\begin{equation}
 w_{S},w_{R}\rightarrow0,
\end{equation}
one has
\begin{equation}
 q_{S}=q_{R}=\frac{1}{\sqrt{3}},
 \qquad
 \psi_{S}^{c}=\psi_{R}^{c}=0.
\end{equation}
Equation~(\ref{eq:bbar_exact}) then becomes
\begin{equation}
 \bar{b}_{\rm Sch}
 =
 -\pi
 +
 \ln\left[
 216(7-4\sqrt{3})
 \right],
 \label{eq:bbar_Sch}
\end{equation}
while
\begin{equation}
 \bar{a}_{\rm Sch}=1.
\end{equation}
These are precisely the standard Schwarzschild strong-deflection
coefficients \cite{Bozza:2002Gravitational}.

\subsection{Hierarchy of near-critical trajectories}
\label{subsec:strong_hierarchy}

The exact result $\bar{a}=1$ also fixes the rate at which successive
near-critical trajectories approach the critical impact parameter.
For a photon accumulating an azimuthal deflection close to
\begin{equation}
 \hat{\alpha}
 \simeq
 2\pi n+\Delta,
 \qquad
 n\gg1,
\end{equation}
For a sequence of near-critical trajectories
connecting fixed source and receiver positions,
consider bending angles satisfying
$\hat\alpha\simeq2\pi n+\Delta$, where $n\gg1$
is the winding number and the residual deflection
$\Delta$ is held fixed. Inverting the leading
strong-deflection expansion
\eqref{eq:SDL_general} gives
\begin{equation}
 \frac{\beta_{n}}{\beta_{c}}-1
 \simeq
 \exp\left(
 \bar{b}_{SR}
 -2\pi n
 -\Delta
 \right).
 \label{eq:beta_n}
\end{equation}
where $n$ is the winding number, $\Delta$ is the residual deflection
with respect to $2\pi n$, and $\beta_n$ denotes the impact parameter
of the corresponding near-critical trajectory. Therefore,
\begin{equation}
  \frac{
 \beta_{n+1}/\beta_{c}-1
 }{
 \beta_{n}/\beta_{c}-1
 }
 \simeq
 e^{-2\pi}.
 \label{eq:universal_hierarchy}
\end{equation}
Thus, at fixed endpoints and residual deflection,
the fractional deviations of successive
near-critical impact parameters from $\beta_c$
approach the universal ratio $e^{-2\pi}$.
The metric parameters modify the accumulation
point $\beta_c$ and the finite-distance offset
$\bar b_{SR}$, but not this leading exponential
rate. This relation characterizes the
near-critical trajectory sequence; predictions
for observable relativistic-image positions
additionally require a specified lens equation
and source--observer geometry.


\section{Optical signatures and parameter dependence}
\label{sec:optical_signatures}

We compare the parameter sensitivities of the analytical optical
quantities, distinguishing fixed physical endpoints from mapped
Kottler endpoints.

\subsection{Hierarchy of optical sensitivities}
\label{subsec:optical_hierarchy}

The exact photon-sphere radius is
\begin{equation}
 \frac{r_{\rm ph}}{M}
 =
 \frac{6}{2+3\eta}.
 \label{eq:signature_rph}
\end{equation}
Relative to the Schwarzschild--(A)dS value $r_{\rm ph}^{(0)}=3M$,
the fractional displacement is therefore
\begin{equation}
  \frac{r_{\rm ph}-r_{\rm ph}^{(0)}}
 {r_{\rm ph}^{(0)}}
 =
 -\frac{3\eta}{2+3\eta}.
 \label{eq:rph_fractional_exact}
\end{equation}
For $|\eta|\ll1$,
\begin{equation}
\frac{r_{\rm ph}-r_{\rm ph}^{(0)}}{r_{\rm ph}^{(0)}}
 =
 -\frac{3}{2}\eta
 +\frac{9}{4}\eta^{2}
 +\mathcal{O}(\eta^{3}).
 \label{eq:rph_fractional_expansion}
\end{equation}
The photon-sphere radius has a linear response to $\eta$.

The behavior of the critical impact parameter is qualitatively
different. From Eq.~(\ref{eq:bc_exact}),
\begin{equation}
 \frac{b_{c}}{M}
 =
 \frac{6\sqrt{3}}
 {\sqrt{
 4-36\lambda-27\eta^{2}-27\eta^{3}
 }}.
 \label{eq:signature_bc}
\end{equation}
Introducing the corresponding Schwarzschild--(A)dS value
\begin{equation}
 \beta_{c}^{(0)}
 =
 \frac{3\sqrt{3}}
 {\sqrt{1-9\lambda}},
\end{equation}
one obtains
\begin{equation}
  \frac{\beta_{c}}{\beta_{c}^{(0)}}
 =
 \sqrt{
 \frac{
 4-36\lambda
 }{
 4-36\lambda-27\eta^{2}-27\eta^{3}
 }
 }.
 \label{eq:bc_relative_exact}
\end{equation}
For small $\eta$,
\begin{equation}
 \frac{\beta_{c}}{\beta_{c}^{(0)}}
 =
 1+
 \frac{27}
 {8(1-9\lambda)}
 \eta^{2}
 +
 \frac{27}
 {8(1-9\lambda)}
 \eta^{3}
 +
 \mathcal{O}(\eta^{4}).
 \label{eq:bc_relative_expansion}
\end{equation}
At fixed $\lambda$, $b_c$ has no term linear in $\eta$.

This difference is also apparent from the derivatives
\begin{equation}
 \left.
 \frac{\partial x_{\rm ph}}{\partial\eta}
 \right|_{\eta=0}
 =
 -\frac{9}{2},
 \qquad
 \left.
 \frac{\partial\beta_{c}}{\partial\eta}
 \right|_{\eta=0}
 =
 0.
 \label{eq:sensitivity_derivatives}
\end{equation}
The linear cancellation follows exactly from the metric.

The finite-distance angular shadow behaves differently again.
Equation~(\ref{eq:shadow_first_order}) gives
\begin{equation}
 \frac{
 \sin\alpha_{\rm sh}
 }{
 (\sin\alpha_{\rm sh})_{0}
 }
 =
 1+
 \frac{3-x_{o}}
 {2F_{0}(x_{o})}\eta
 +\mathcal{O}(\eta^{2}).
 \label{eq:shadow_signature}
\end{equation}
The local redshift factor generically restores linear sensitivity.

Similarly, the leading weak-deflection term linear in $\eta$ at
vanishing cosmological parameter, found in Sec.~\ref{sec:weak}, is
\begin{equation}
 \delta\hat{\alpha}_{\eta}
 =
 \eta
 \left(
 \frac{s_{R}}{\sqrt{1-s_{R}^{2}}}
 +
 \frac{s_{S}}{\sqrt{1-s_{S}^{2}}}
 \right),
 \label{eq:weak_signature}
\end{equation}
which is the $hg$ component and depends on the finite positions of
the source and receiver. At nonzero cosmological parameter, the
second-order $g\ell$ term is also linear in the deformation and
must be retained as in Eq.~\eqref{eq:deflection_weak_main}.

The logarithmic strong-deflection coefficient is
\begin{equation}
 \bar{a}=1,
 \label{eq:signature_abar}
\end{equation}
independently of both $\eta$ and $\lambda$. The regular coefficient
$\bar{b}_{SR}$, by contrast, retains parameter dependence through
$\beta_{c}$, the local endpoint angles, and the quantities $q_{S,R}$
defined in Sec.~\ref{subsec:bbar}. Thus the deformation changes
the location and offset of the near-critical trajectory sequence
without changing the universal logarithmic rate at which the
critical orbit is approached.

At fixed $M$, $\lambda$, and physical areal
endpoint radii, the preceding results establish
a hierarchy in the leading deformation corrections.
For weak deflection, the impact parameter $b$
is also held fixed within the perturbative domain.
Defining $\Delta Q=Q(\eta,\lambda)-Q(0,\lambda)$,
the hierarchy takes the form
\begin{equation}
\begin{gathered}
\frac{\Delta r_{\rm ph}}{M}
=\mathcal{O}(\eta),
\qquad
\Delta\beta_c=\mathcal{O}(\eta^2),\\
\Delta\alpha_{\rm sh}
=\mathcal{O}(\eta),
\qquad
\Delta\hat\alpha_{\rm weak}
=\mathcal{O}(\eta),
\qquad
\bar a=1.
\end{gathered}
\label{eq:signature_hierarchy}
\end{equation}
These orders describe the generic leading corrections
under the stated comparison prescription. In
particular, the angular responses depend on the
source and observer positions and are not
independent signatures of the underlying
gravitational action. Table~\ref{tab:optical_sensitivity} summarizes these responses.

\begin{table}[t]
\caption{
Leading dependence of the principal optical quantities on the
BI-$f(R)$ deformation parameter near $\eta=0$, at fixed
$\lambda$ and fixed source/observer positions where applicable. Here $\hat{\alpha}_{\rm weak}$ represents weak-deflection angle.
}
\label{tab:optical_sensitivity}
\begin{ruledtabular}
\begin{tabular}{lcc}
Quantity & Leading $\eta$ dependence & Explicit $\lambda$ dependence\\
\hline
$r_{\rm ph}/M$ & $\mathcal{O}(\eta)$ & No\\
$b_{c}/M$ & $\mathcal{O}(\eta^{2})$ & Yes\\
$\alpha_{\rm sh}$ & $\mathcal{O}(\eta)$ & Yes\\
$\hat{\alpha}_{\rm weak}$ & $\mathcal{O}(\eta)$ & Yes\\
$\bar{a}$ & None & None\\
$\bar{b}_{SR}$ & Parameter dependent & Yes
\end{tabular}
\end{ruledtabular}
\end{table}

\subsection{Physical interpretation and scope of the contribution}
\label{subsec:stage3_scope}

The hierarchy above is defined at fixed $M$, $\lambda$, and
physical areal endpoint radii $r_i$. It is not a set of signatures
unique to Born--Infeld--$f(R)$ gravity. Equation~\eqref{eq:stage3_map}
places the physical photon sphere at $\rho_{\rm ph}=3M$;
its displacement in $r$ reflects the areal-radius mapping.
Similarly, $\beta_c=3\sqrt3/\sqrt{1-9\lambda_{\rm eff}}$ has no
linear deformation because $\lambda_{\rm eff}-\lambda=O(\eta^2)$.
The identity $\bar a=1$ follows from the same optical structure.

At fixed $r_i$, however, $\rho_i=r_i/(1-\eta r_i/2M)$ varies
linearly with $\eta$. Local angles and finite-distance deflection
can therefore change at first order. These are well-defined
physical-metric comparisons when endpoint areal radii and mass
normalization are specified, but do not distinguish this gravity
model from a Kottler system with the mapped endpoint configuration.
Conversely, fixing $\lambda_{\rm eff}$, $b/M$, and $\rho_i/M$
gives identical direct-ray angular predictions throughout the
overlapping mapped domain. Optical angles alone cannot remove this
conformal degeneracy without additional physical information about
distances, matter coupling, or boundary conditions.

The contribution is consequently the consistent application of this
known optical structure to a specified Palatini branch: a curvature-dependent
reconstruction, its admissible parameter domain, and an explicit
finite-distance interpretation with a finite mapped outer boundary.
These restrictions matter even though the local optical geometry
is known. For $\eta<0$, the exterior maps only to
$\rho(r_h)<\rho<2M/|\eta|$; replacing its outer endpoint by Kottler
infinity would change the physical lensing configuration. An observational test fixing the physical endpoint configuration
is beyond the scope of this work.
The photon-sphere, weak-deflection, and strong-deflection formulas
should be read as consequences and checks of that structure, rather
than independent discoveries. The results do not establish that the
underlying gravitational actions, timelike motion, or perturbation
spectra are equivalent.

\subsection{Parameter degeneracies}
\label{subsec:parameter_degeneracies}

The critical impact parameter depends on
\begin{equation}
 \mathcal{D}(\eta,\lambda)
 \equiv
 4-36\lambda-27\eta^{2}-27\eta^{3}.
 \label{eq:D_definition}
\end{equation}
Thus $b_c$ alone constrains a parameter combination. Its level curves satisfy
\begin{equation}
 36\lambda
 +27\eta^{2}
 +27\eta^{3}
 =
 \mathrm{const}.
 \label{eq:bc_degeneracy}
\end{equation}

Near $\eta=0$, the dependence of $b_{c}$ on the deformation is
quadratically suppressed. At the level of the unconstrained metric
family, the first term distinguishing opposite signs of $\eta$ enters
at cubic order. In the physically admissible AdS sector, however, the
Palatini-regularity condition \eqref{eq:eta_AdS_regular} removes the
positive-$\eta$ branch, so this formal sign degeneracy does not survive
as a physical ambiguity.

A nontrivial degeneracy between $\eta$ and $\lambda$ nevertheless
remains through Eq.~\eqref{eq:bc_degeneracy}. Moreover, because the
leading deformation of $b_{c}$ is of order $\eta^{2}$, the critical
impact parameter alone is intrinsically insensitive to sufficiently
small deviations from the Schwarzschild--AdS geometry. The
finite-distance shadow angle and weak-deflection angle retain linear
sensitivity to $\eta$ and can therefore provide complementary
information even within the one-sided physical domain $\eta\leq0$.

The photon-sphere coordinate radius itself is not a directly
measured observable and should not be treated as such. Its main
role is to characterize the underlying null-geodesic structure and
to determine observable quantities such as $b_{c}$ and the shadow
angle. The physically relevant conclusion is therefore not that
$r_{\rm ph}$ can independently determine $\eta$, but rather that
the different orders of parameter dependence inherited by the
observable optical quantities provide complementary information.

\subsection{Role of the cosmological parameter}
\label{subsec:lambda_signatures}

The cosmological parameter exhibits a particularly clear separation
from the BI-$f(R)$ deformation. It cancels completely
from the photon-sphere equation, so that
\begin{equation}
 \frac{\partial x_{\rm ph}}{\partial\lambda}=0.
 \label{eq:rph_lambda}
\end{equation}
It also cancels from the local stability combination and therefore
from the leading strong-deflection coefficient,
\begin{equation}
 \frac{\partial\bar{a}}{\partial\lambda}=0.
\end{equation}

By contrast, $\lambda$ contributes directly to the critical impact
parameter. From Eq.~(\ref{eq:signature_bc}),
\begin{equation}
 \frac{\partial\beta_{c}}{\partial\lambda}
 =
 \frac{
 108\sqrt{3}
 }{
 \left(
 4-36\lambda-27\eta^{2}-27\eta^{3}
 \right)^{3/2}
 },
 \label{eq:bc_lambda_derivative}
\end{equation}
which is positive throughout the admissible domain. At fixed
$\eta$, increasing $\lambda$ therefore increases the critical impact
parameter. The formal metric divergence at
\begin{equation}
\mathcal D(\eta,\lambda)=0
\label{eq:D_boundary}
\end{equation}
cannot be approached within the chosen quadratic model: $K<0$
implies $\mathcal D=4-9K>4$ and $\beta_c<3\sqrt3$.
At fixed $\eta$, increasing $\lambda$ instead reaches the excluded
$K=0$ boundary, where $\beta_c\to3\sqrt3$ remains finite.

The same parameter also enters the finite-distance shadow through
the observer redshift factor, contributes to the weak-deflection
angle through finite-distance terms, and affects the regular
strong-deflection coefficient. Thus, although $\lambda$ has no
effect on the coordinate location of the photon sphere, it remains
relevant for observable optical scales.

\subsection{Admissible parameter domain}
\label{subsec:optical_admissible_domain}

The geometric condition $-2/3<\eta\leq0$ must be intersected
with the selected branch domain \eqref{eq:stage2_domain}.
For the chosen $\xi<0$, $\epsilon<0$ action this gives
\begin{equation}
-\frac23<\eta\leq0,\qquad K<0.
\label{eq:domain_final_AdS}
\end{equation}
The boundary $\lambda_K(\eta)=-3\eta^2(1+\eta)/4$ is excluded.
At fixed $-1/9<\lambda<0$, let $\eta_*(\lambda)$ be the unique
root in $(-2/3,0)$ of
\begin{equation}
3\eta_*^2(1+\eta_*)+4\lambda=0.
\label{eq:stage2_eta_boundary}
\end{equation}
Uniqueness follows because $d[3\eta^2(1+\eta)]/d\eta
=3\eta(2+3\eta)<0$ on that interval. The allowed interval is
$\eta_*<\eta\leq0$. For $\lambda\leq-1/9$, the full
interval $-2/3<\eta\leq0$ satisfies $K<0$.

\begin{figure}[t]
\centering
\includegraphics[width=0.48\textwidth]{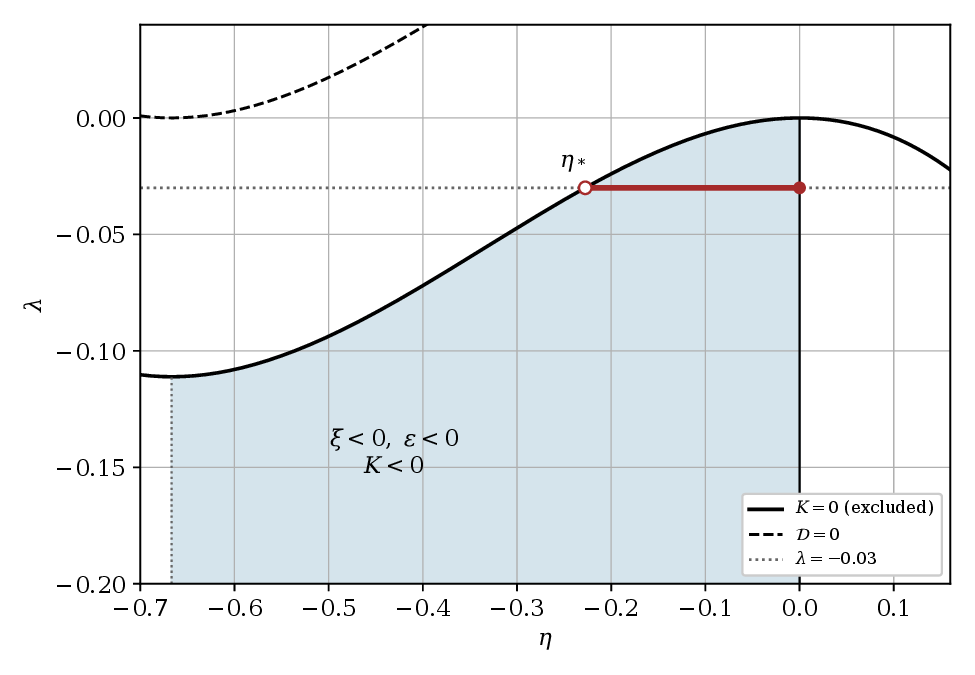}
\caption{Background admissibility for the selected $\xi<0$,
$\epsilon<0$ theory. Shading denotes
$-2/3<\eta\leq0$ and $\lambda<\lambda_K(\eta)$.
The solid $K=0$ curve is excluded; the dashed
$\mathcal D=0$ curve lies outside this domain. The dotted
reference line $\lambda=-0.03$ has the allowed segment
$\eta_*<\eta\leq0$ marked in red, with its excluded lower
endpoint shown by an open circle. The event horizon and photon
sphere satisfy Eq.~\eqref{eq:stage2_ordering} throughout the shading.}
\label{fig:parameter_domain}
\end{figure}

For $M=1$, $\lambda=-0.03$, the admissible interval is
\begin{equation}
-0.2275610403\ldots<\eta\leq0.
\label{eq:eta_original_regular}
\end{equation}
Figure~\ref{fig:parameter_domain} displays this admissible domain.
The lower endpoint is excluded by the auxiliary normalization,
not by disappearance of the physical event horizon. Indeed, at
$K=0$ the formal metric still has the simple positive root
$x_+=2/(1+\eta)$; the double root $2/\eta$ is negative.
It is the reconstructed nondegenerate branch that fails there.
As this boundary is approached at fixed $M,\xi$,
$C_2^2\to\infty$ and $u\to0$ at fixed radius, even though the
physical metric and optical quantities have finite limits.
The other endpoint $\eta=0$, $\lambda<0$ is included and gives
a nondegenerate Schwarzschild--AdS solution.

All numerical optical curves use Eq.~\eqref{eq:eta_original_regular}
and the solution-parameter prescription \eqref{eq:fixed_scan}, rather
than varying $C_1$ while holding $C_2,C_3$ fixed. The selected
interval therefore follows from the supporting theory as well as
the geometry. Figure~\ref{fig:horizon_photon} illustrates the
analytically established horizon ordering.

\subsection{Implications for numerical analysis}
\label{subsec:numerical_strategy}

Since $r_{\rm ph}$ and $b_c$ are known analytically, numerical work
is limited to admissibility and horizon illustrations and an independent
strong-deflection check.

\begin{figure}[t]
\centering
\includegraphics[width=0.48\textwidth]{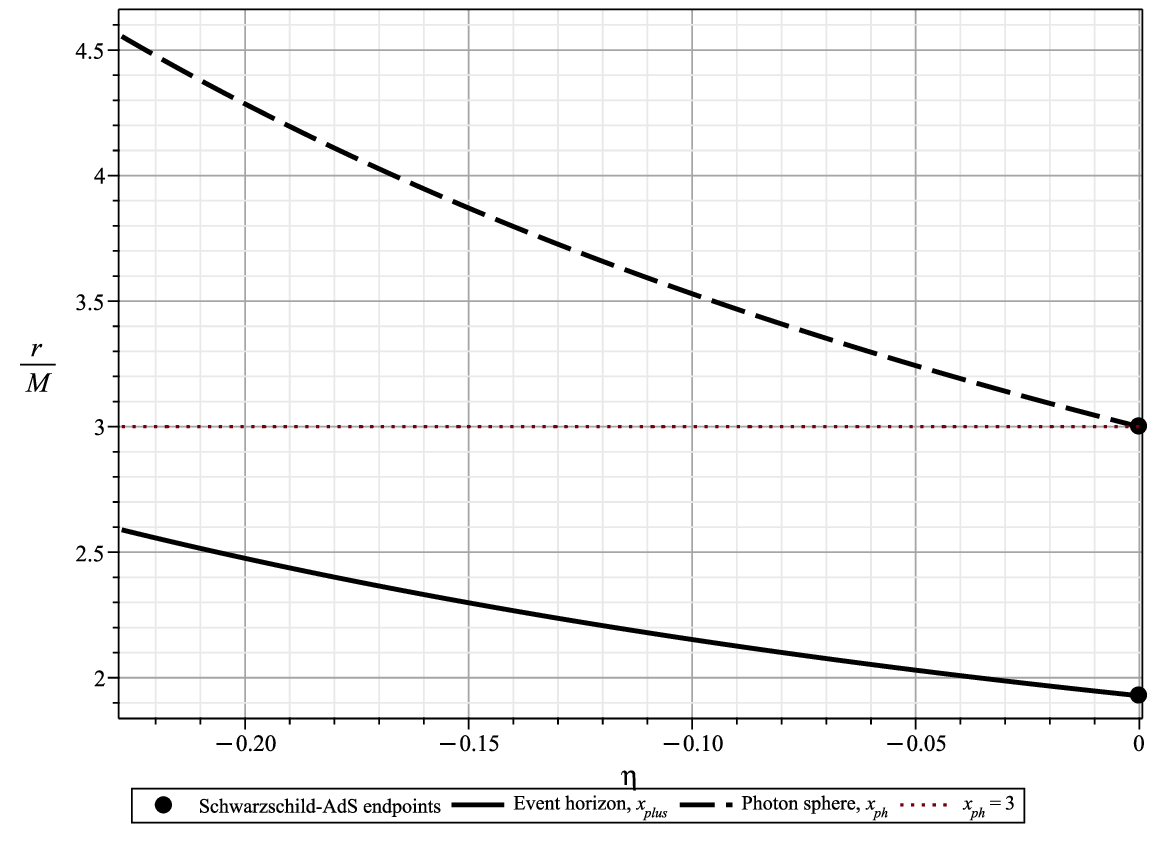}
\caption{Event-horizon radius $x_{+}$ and physical photon-sphere
radius $x_{\rm ph}$ as functions of $\eta$ for $\lambda=-0.03$.
The open lower boundary of the parameter interval is excluded;
the curves represent the selected near-Schwarzschild branch. The photon sphere remains outside the
event horizon throughout the interval.}
\label{fig:horizon_photon}
\end{figure}

For the reference value $\lambda=-0.03$, the numerical analysis is
restricted to the Palatini-regular near-Schwarzschild interval
\eqref{eq:eta_original_regular}. As shown in
Fig.~\ref{fig:horizon_photon}, the event horizon and physical
photon-sphere radii satisfy $x_+<x_{\rm ph}$ throughout this range.

The relative optical deviations are defined by

\begin{equation}
 \delta_{\rm ph}
 \equiv
 \frac{r_{\rm ph}-3M}{3M},
 \label{eq:delta_ph}
\end{equation}
and
\begin{equation}
 \delta_{b}
 \equiv
 \frac{\beta_{c}-\beta_{c}^{(0)}}
 {\beta_{c}^{(0)}},
 \label{eq:delta_bc}
\end{equation}
together with representative finite-distance values of
$\alpha_{\rm sh}$, $\hat{\alpha}$, and $\bar{b}_{SR}$.

\begin{figure}[t]
\centering
\includegraphics[width=0.48\textwidth]{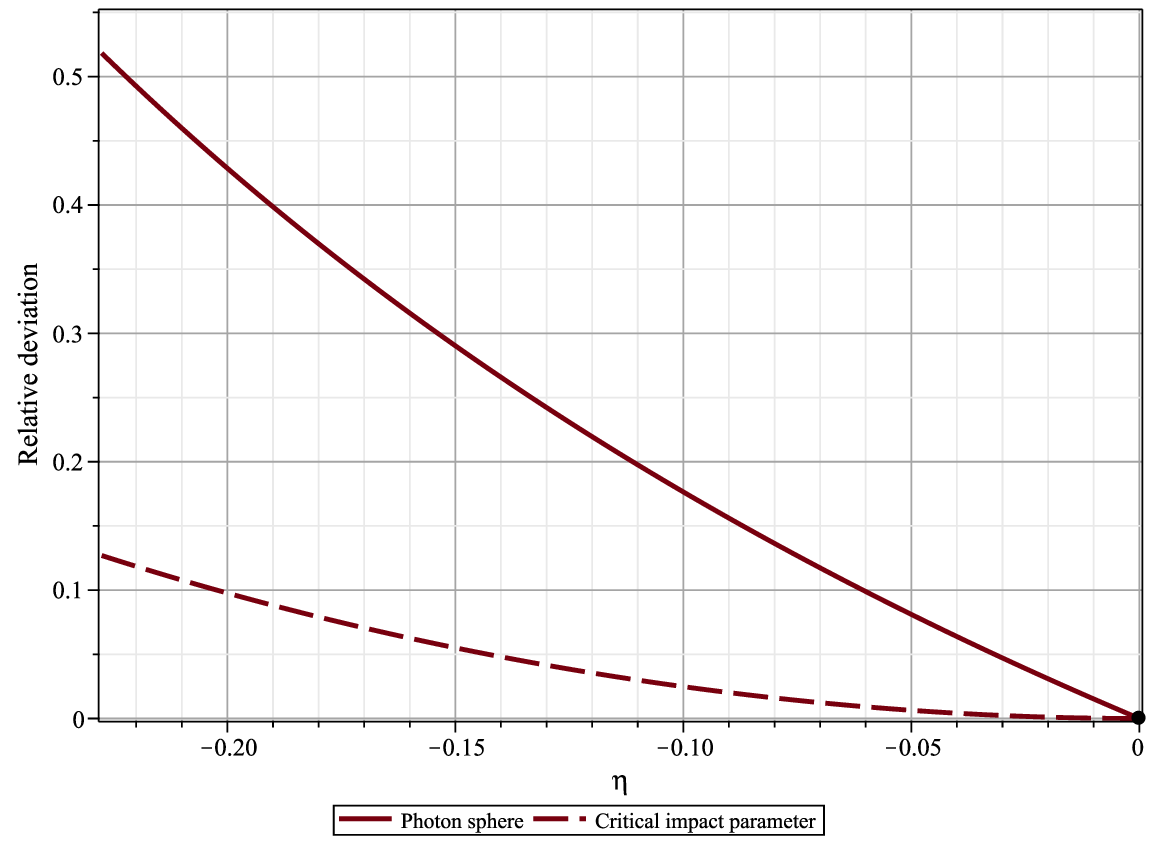}
\caption{Relative deviations of the photon-sphere radius
$\delta_{\rm ph}$ (solid) and critical impact parameter $\delta_b$
(dashed) from their Schwarzschild--AdS values, for $\lambda=-0.03$.
The domain is $\eta_*<\eta\leq0$; the lower endpoint is excluded.
The leading near-$\eta=0$ responses are linear and quadratic,
respectively.}
\label{fig:relative_deviations}
\end{figure}

Figure~\ref{fig:relative_deviations} compares these two quantities and
makes explicit the linear sensitivity of the photon-sphere radius and
the quadratic leading response of the critical impact parameter.

These plots illustrate the analytical results; the independent
strong-deflection validation is given in
Sec.~\ref{subsec:strong_numerical_validation}.

\section{Conclusions and discussion}
\label{sec:conclusions}

We have investigated null-geodesic optics on a
quadratic BI-$f(R)$ Palatini vacuum branch,
reconstructing the supporting curvature function
while retaining the dependence $u=u(\mathcal R)$.
The reconstruction and action-constant tuning are
derived in Appendix~\ref{app:reconstruction}, while
the metric and connection field equations are
verified in Appendix~\ref{app:field_verification}.
For the selected $\xi<0$, $\epsilon<0$ theory,
combining the adopted Palatini-scalar regularity
criterion with the photon-sphere and fixed-theory
constraints yields $-2/3<\eta\leq0$ and $K<0$.
The resulting exterior has a unique simple positive
horizon and an unstable photon sphere outside it.
These background consistency conditions establish
neither dynamical stability nor an
Einstein--Hilbert limit of the tuned action.

The exact Mannheim--Kazanas identification and conformal Kottler
mapping organize the optical results. In particular,
\begin{equation}
\frac{r_{\rm ph}}M=\frac6{2+3\eta},\qquad
\frac{b_c}M=\frac{3\sqrt3}{\sqrt{1-9\lambda_{\rm eff}}},
\end{equation}
with $\lambda_{\rm eff}=\lambda+3\eta^2(1+\eta)/4$.
At fixed $\lambda$, the photon-sphere radius changes linearly in
$\eta$, whereas $b_c$ first changes quadratically. The optical
metric and local angles agree exactly with Kottler at the mapped
endpoints. Consequently, sensitivities at fixed physical areal
radii include changes in the mapped endpoint positions and do not
identify the underlying gravitational action uniquely.

For static exterior observers, the capture boundary satisfies
$\sin\alpha_{\rm sh}=b_c\sqrt{f(r_o)}/r_o$, with the angular branch
specified in Eq.~\eqref{eq:stage5_shadow_branch}. The limiting angle
as $r_o\to\infty$ is finite in AdS. For $\eta<0$, this physical
limit corresponds to the finite Kottler radius $2M/|\eta|$, not
Kottler infinity. A visible dark image additionally requires an
illumination model and appropriate AdS boundary conditions; the
present result specifies the geodesic capture boundary.

The finite-distance weak-deflection expansion uses a consistent
counting in $h=M/b$, $g=\eta b/M$, and $\ell=\Lambda b^2$.
Equation~\eqref{eq:deflection_weak_main} includes all terms through
total degree two. The term of order $g$ alone cancels, while the
$hg$ endpoint correction survives alongside $g^2$ and $g\ell$.
Exact quadrature supports the cubic remainder for the tested
finite-domain configurations. In the strong-deflection regime,
$\bar a=1$ exactly, and the finite-distance regular coefficient
has the closed expression \eqref{eq:bbar_exact}. Its relation to
known Schwarzschild results and the numerical convergence tests
are given in Sec.~\ref{sec:strong}.

The principal contribution of this work is
therefore the consistent realization of the
known conformal optical structure within a
restricted BI-$f(R)$ Palatini vacuum branch,
together with its admissibility conditions
and finite-distance interpretation.
As shown in Sec.~\ref{subsec:conformal_freedom},
the tuned vacuum equations admit conformal
freedom, while the reciprocal-metric ansatz
selects the static subclass investigated here.
Although its null-geodesic observables are
inherited from the corresponding Kottler
geometry, the supporting field equations
and physical parameter restrictions are
theory dependent. Distinguishing the
underlying gravitational model consequently
requires additional physical information
beyond these optical observables, potentially
including matter couplings, independent
distance measurements, or perturbative dynamics.

A natural extension is to investigate time-dependent black-hole
solutions within the same BI-$f(R)$ theory, including their horizon
structure and evolving optical properties, motivated by recent studies
of dynamical black holes and time-dependent compact objects
\cite{Nojiri:2026DynamicalShadows,Nojiri:2025DynamicalBH}.
A complementary direction is to explore whether this Palatini theory
admits regular wormhole geometries, examining their throat conditions,
traversability, and the role of matter energy conditions, in connection
with recent developments on non-stationary and cosmological wormholes
\cite{Alencar:2027NonstationaryWormholes,Katsuragawa:2026Wormholes}.
Both extensions require an independent analysis of the field equations
and the regularity of the physical and auxiliary geometries.

\appendix
\section{Vacuum equations and curvature-function reconstruction}
\label{app:reconstruction}

We first derive the vacuum equations from the action, then impose
 the conformal-Ricci branch and reconstruct the curvature function.
The auxiliary geometry and the explicit black-hole checks are
presented in Appendices~\ref{app:auxiliary_geometry} and
\ref{app:field_verification}, respectively.

\subsection{Independent metric and connection variations}

We use $R^\rho{}_{\sigma\mu\nu}=\partial_\mu\Gamma^\rho_{\nu\sigma}
-\partial_\nu\Gamma^\rho_{\mu\sigma}
+\Gamma^\rho_{\mu\alpha}\Gamma^\alpha_{\nu\sigma}
-\Gamma^\rho_{\nu\alpha}\Gamma^\alpha_{\mu\sigma}$ and
$R_{\sigma\nu}=R^\rho{}_{\sigma\rho\nu}$.
Independent metric variation uses
$\delta_g\mathcal R=-\mathcal R^{\mu\nu}\delta g_{\mu\nu}$
and the determinant identity. Connection variation uses
$\delta R_{\mu\nu}=\nabla^\Gamma_\rho\delta\Gamma^\rho_{\nu\mu}
-\nabla^\Gamma_\nu\delta\Gamma^\rho_{\rho\mu}$.
For compactly supported variations the boundary term vanishes.
With the weight-one density $\Pi^{\mu\nu}=\sqrt{-q}q^{\mu\nu}
+\alpha\sqrt{-g}\mathscr F_{\mathcal R}g^{\mu\nu}$, it gives
$\nabla^\Gamma_\rho\Pi^{\mu\nu}
-\delta^{(\nu}_\rho\nabla^\Gamma_\sigma\Pi^{\mu)\sigma}=0$;
contraction yields $\nabla^\Gamma_\rho\Pi^{\mu\nu}=0$ in four
dimensions. Thus Eqs.~\eqref{eq:fixed_metric_eom} and
\eqref{eq:fixed_connection_eom} precede the conformal ansatz.

For clarity, the resulting metric equation is
\begin{equation}
\begin{split}
0={}&\frac{\sqrt{-q}}{\sqrt{-g}}q^{\mu\nu}
-\left(\lambda_{\rm BI}-\frac{\alpha\epsilon}{2}\mathscr F\right)
g^{\mu\nu}\\
&-\alpha\epsilon\mathscr F_{\mathcal R}\mathcal R^{\mu\nu},
\end{split}
\label{eq:app_metric_equation}
\end{equation}
where $\mathcal R^{\mu\nu}=g^{\mu\rho}g^{\nu\sigma}
R_{\rho\sigma}(\Gamma)$ and $q^{\mu\nu}$ is the matrix inverse
of $q_{\mu\nu}$.

\subsection{Reduction on the conformal-Ricci branch}

In four dimensions, the branch condition gives
\begin{equation}
\begin{gathered}
R_{\mu\nu}(\Gamma)=\frac{\mathcal R}{4}g_{\mu\nu},\qquad
q_{\mu\nu}=p g_{\mu\nu},\\
p=1+\frac{\epsilon\mathcal R}{4}>0.
\end{gathered}
\end{equation}
Hence $q=p^4g$, and
\begin{equation}
\frac{\sqrt{-q}}{\sqrt{-g}}=p^2,\qquad
q^{\mu\nu}=\frac{g^{\mu\nu}}p,\qquad
\mathcal R^{\mu\nu}=\frac{\mathcal R}{4}g^{\mu\nu}.
\end{equation}
Substitution into Eq.~\eqref{eq:app_metric_equation} yields
\begin{equation}
\left[p-\lambda_{\rm BI}+\frac{\alpha\epsilon}{2}\mathscr F
-\frac{\alpha\epsilon}{4}\mathcal R\mathscr F_{\mathcal R}
\right]g^{\mu\nu}=0.
\end{equation}
Contracting with $g_{\mu\nu}$, using
$g_{\mu\nu}g^{\mu\nu}=4$, therefore gives
\begin{equation}
p-\lambda_{\rm BI}+\frac{\alpha\epsilon}{2}\mathscr F
-\frac{\alpha\epsilon}{4}\mathcal R\mathscr F_{\mathcal R}=0.
\label{eq:fixed_scalar_eom}
\end{equation}
No functional form of $\mathscr F$ has been assumed in this reduction.

\subsection{Reconstruction for nonconstant curvature}

When $\mathcal R$ varies over an interval,
Eq.~\eqref{eq:fixed_scalar_eom} constrains the curvature function
throughout that interval. Substituting $p$ and rearranging gives
\begin{equation}
\mathcal R\frac{d(\alpha\mathscr F)}{d\mathcal R}
-2\alpha\mathscr F
=\mathcal R+\frac{4(1-\lambda_{\rm BI})}{\epsilon}.
\label{eq:app_reconstruction_ode}
\end{equation}
For $\mathcal R\ne0$, division by $\mathcal R^3$ yields
\begin{equation}
\frac{d}{d\mathcal R}\left(\frac{\alpha\mathscr F}{\mathcal R^2}\right)
=\frac1{\mathcal R^2}
+\frac{4(1-\lambda_{\rm BI})}{\epsilon\mathcal R^3}.
\end{equation}
Integration gives
\begin{equation}
\frac{\alpha\mathscr F}{\mathcal R^2}
=a-\frac1{\mathcal R}
+\frac{2(\lambda_{\rm BI}-1)}{\epsilon\mathcal R^2},
\end{equation}
so that
\begin{equation}
\alpha\mathscr F(\mathcal R)
=a\mathcal R^2-\mathcal R
+\frac{2(\lambda_{\rm BI}-1)}{\epsilon}.
\label{eq:app_reconstructed_function}
\end{equation}
Here $a$ is an integration constant with dimension $L^2$.
The polynomial also satisfies Eq.~\eqref{eq:app_reconstruction_ode}
at $\mathcal R=0$. A constant-curvature solution constrains only
$\mathscr F$ and its derivative at that value and does not determine
the full function. Extending the reconstructed polynomial beyond
the sampled curvature interval specifies the model.

\subsection{Constant term and direct substitution}

To keep the integration constant explicit, write
$\alpha\mathscr F=a\mathcal R^2-\mathcal R+\alpha C_5$.
Substitution gives
\begin{equation}
\begin{split}
0={}&1-\lambda_{\rm BI}+\frac{\alpha\epsilon C_5}{2}\\
&+\epsilon\mathcal R(\tfrac14-\tfrac12+\tfrac14)
+a\epsilon\mathcal R^2(\tfrac12-\tfrac12).
\end{split}
\label{eq:app_metric_residual}
\end{equation}
Hence the full metric equation fixes
\begin{equation}
1-\lambda_{\rm BI}+\frac{\alpha\epsilon C_5}{2}=0,
\label{eq:app_C5_condition}
\end{equation}
in agreement with Eq.~\eqref{eq:app_reconstructed_function}.

\section{Auxiliary geometry and curvature scalars}
\label{app:auxiliary_geometry}

\subsection{Connection compatibility}

On the conformal-Ricci branch, the connection density reduces to
\begin{equation}
\Pi^{\mu\nu}=\sqrt{-g}\,u g^{\mu\nu},\qquad
u\equiv p+\alpha\mathscr F_{\mathcal R}.
\end{equation}
For $u>0$, define $h_{\mu\nu}=u g_{\mu\nu}$. In four dimensions,
\begin{equation}
\sqrt{-h}\,h^{\mu\nu}=\sqrt{-g}\,u g^{\mu\nu}.
\end{equation}
The torsion-free connection equation therefore gives
$\Gamma=\Gamma(h)$. Combining this result with the branch condition,
\begin{equation}
R_{\mu\nu}(h)=\frac{\mathcal R}{4u}h_{\mu\nu},\qquad
R(h)\equiv h^{\mu\nu}R_{\mu\nu}(h)=\frac{\mathcal R}{u}.
\end{equation}
The contracted Bianchi identity for $h_{\mu\nu}$ then implies
\begin{equation}
\frac14\partial_\nu\left(\frac{\mathcal R}{u}\right)
=\frac12\partial_\nu\left(\frac{\mathcal R}{u}\right),
\end{equation}
so $\mathcal R/u$ is constant on each connected regular patch,
even before specifying the reconstructed function.

\subsection{Identification of the curvature scale}

Equation~\eqref{eq:app_reconstructed_function} gives
\begin{equation}
\begin{split}
u&=1+\frac{\epsilon\mathcal R}{4}+2a\mathcal R-1
=\xi\mathcal R,\\
\xi&\equiv\frac\epsilon4+2a.
\end{split}
\end{equation}
On the nondegenerate branch, $u>0$ requires $\xi\ne0$ and
$\mathcal R\ne0$. Consequently,
\begin{equation}
R_{\mu\nu}(h)=\frac{h_{\mu\nu}}{4\xi},\qquad
R(h)=\frac1\xi,\qquad \mathcal R=\frac u\xi.
\label{eq:app_auxiliary_curvatures}
\end{equation}
The two scalars use different inverse metrics in the contraction:
$R(h)$ is constant, whereas $\mathcal R$ can vary through $u$.
The auxiliary cosmological constant is $\Lambda_h=1/(4\xi)$.
The geometric possibility $\mathcal R/u=0$ is separate; for the
reconstructed model it would give $u=0$ and is excluded here.

\subsection{Relation to the earlier reconstruction}

The earlier reconstruction in Ref.~\cite{Kibaroglu:2026BI_BH}
treated $u$ as constant with respect to $\mathcal R$ during integration. Here we retain its
curvature dependence. The resulting correction follows directly from
\begin{equation}
\alpha\mathscr F_{\mathcal R}
=u-1-\frac{\epsilon\mathcal R}{4},\qquad u=\xi\mathcal R.
\end{equation}
On the varying-curvature branch, integration gives
\begin{equation}
\alpha\mathscr F
=\left(\frac{\xi}{2}-\frac{\epsilon}{8}\right)
\mathcal R^2-\mathcal R+\alpha C_5,
\label{eq:app_corrected_integration}
\end{equation}
so that $a=\xi/2-\epsilon/8$ in Eq.(\ref{eq:app_reconstructed_function}).
Treating $u$ as independent of $\mathcal R$ instead gives the
earlier expression
$-\epsilon\mathcal R^2/8+(u-1)\mathcal R+\alpha C_5$.
After imposing $u=\xi\mathcal R$, its derivative is
$(2\xi-\epsilon/4)\mathcal R-1$, rather than the required
$(\xi-\epsilon/4)\mathcal R-1$.
Therefore, the curvature-dependent reconstruction therefore improves the
earlier integration on this branch.

\section{Black-hole solution: consistency and parameter constraints}
\label{app:field_verification}

\subsection{Conformal Ricci tensor and component checks}

The Levi--Civita connection of $h_{\mu\nu}=u g_{\mu\nu}$ gives
\begin{equation}
\begin{split}
R_{\mu\nu}(h)={}&R_{\mu\nu}(g)-\nabla_\mu\nabla_\nu\ln u
-\tfrac12g_{\mu\nu}\Box\ln u\\
&+\tfrac12\partial_\mu\ln u\,\partial_\nu\ln u
-\tfrac12g_{\mu\nu}(\nabla\ln u)^2,
\end{split}
\label{eq:app_conformal_Ricci}
\end{equation}
with physical-metric derivatives on the right.
Define $A_u=u'/u$ and $B_u=u''/u$, with primes denoting $r$
derivatives. The three independent diagonal component ratios are
\begin{align}
\frac{R_{tt}(h)}{g_{tt}}={}&
-\frac{f''}{2}-\frac{fB_u}{2}-f'A_u
-\frac{f'}r-\frac{fA_u}r,
\label{eq:app_Rtt}\\
\frac{R_{rr}(h)}{g_{rr}}={}&
-\frac{f''}{2}-\frac{3fB_u}{2}-f'A_u
+\frac{3fA_u^2}{2}-\frac{f'}r-\frac{fA_u}r,
\label{eq:app_Rrr}\\
\frac{R_{\theta\theta}(h)}{r^2}={}&
-\frac{fB_u}{2}-\frac{f'A_u}{2}-\frac{f'}r
-\frac{2fA_u}r-\frac f{r^2}+\frac1{r^2}.
\label{eq:app_Rangular}
\end{align}
Spherical symmetry gives
$R_{\phi\phi}=\sin^2\theta R_{\theta\theta}$, and the off-diagonal
components vanish. Substitution of Eqs.~\eqref{eq:f_original},
\eqref{eq:Mrelation}, and \eqref{eq:u_function} into each ratio
gives the same expression,
\begin{equation}
\frac{R_{tt}(h)}{g_{tt}}
=\frac{R_{rr}(h)}{g_{rr}}
=\frac{R_{\theta\theta}(h)}{r^2}
=\frac{K}{4M^2v^2}=\frac{\mathcal R}{4}.
\label{eq:app_all_Ricci}
\end{equation}

These component ratios are evaluated in a static coordinate patch.
The tensor relation extends across a regular horizon in
horizon-penetrating coordinates when $u$ is smooth and nonzero.

\subsection{Normalization and consistency with both field equations}

For $u=4/(C_2^2v^2)$ and
$\mathcal R=K/(M^2v^2)$, the relation $u=\xi\mathcal R$ fixes
\begin{equation}
\xi C_2^2K=4M^2.
\end{equation}
This is Eq.~\eqref{eq:fixed_constraint}, which relates the solution
constants to the reconstructed model. With this normalization,
$\Pi^{\mu\nu}=\sqrt{-h}h^{\mu\nu}$ verifies the connection equation,
while Eq.~\eqref{eq:app_metric_residual} verifies every component
of the metric equation. Both checks require a regular patch with
$u>0$ and $p=1+\epsilon\mathcal R/4>0$.

\subsection{Action expansion and the metric cosmological parameter}

In the small-$\epsilon$ density, the constant contribution
$(1-\lambda_{\rm BI})/\epsilon+\alpha C_5/2$ vanishes by
Eq.~\eqref{eq:app_C5_condition}; the linear-curvature terms also cancel.
At fixed $a$ and $|\epsilon R^\mu{}_{\nu}(\Gamma)|\ll1$,
\begin{equation}
\frac{\mathcal L_{\rm grav}}{\sqrt{-g}}
=\left(\frac a2+\frac\epsilon8\right)\mathcal R^2
-\frac\epsilon4 R_{\mu\nu}(\Gamma)R^{\mu\nu}(\Gamma)
+O(\epsilon^2).
\label{eq:app_no_EH}
\end{equation}
The cancellation does not set the metric parameter $\Lambda$ to zero:
Eq.~\eqref{eq:fixed_constraint} instead implies
\begin{equation}
\Lambda=\frac1{\xi C_2^2}
-\frac{3\eta^2(1+\eta)}{4M^2}.
\label{eq:app_metric_Lambda}
\end{equation}
Thus the constant action density must not be identified with
$\Lambda$.

\section*{Declaration of competing interest }

The author declares no competing financial interests
or personal relationships that could have appeared to influence the
work reported in this paper.

\section*{Declaration of generative AI and AI-assisted technologies in the writing process}

The author used ChatGPT and Claude during manuscript preparation for text editing. The author takes
responsibility for the accuracy and final content of the publication.

\section*{Data availability }

No external observational data were used.
\bibliographystyle{apsrev4-2}
\bibliography{BI_fR_Optical_Properties}

\end{document}